\documentclass[pdflatex]{sn-jnl}

\usepackage{graphicx}%
\usepackage{multirow}%
\usepackage{amsmath,amssymb,amsfonts}%
\usepackage{amsthm}%
\usepackage{mathrsfs}%
\usepackage[title]{appendix}%
\usepackage{xcolor}%
\usepackage{textcomp}%
\usepackage{manyfoot}%
\usepackage{booktabs}%
\usepackage{algorithm}%
\usepackage{algorithmicx}%
\usepackage{algpseudocode}%
\usepackage{listings}%
\usepackage[switch]{lineno}
\usepackage[numbers]{natbib}
\usepackage{array}
\usepackage{longtable}
\usepackage{xurl}
\usepackage{hyperref}
\usepackage{placeins}
\usepackage{rotating}
\usepackage{siunitx}
\usepackage{subcaption}
\usepackage{tikz}
\usetikzlibrary {arrows.meta,bending, positioning, shapes, shapes.multipart, calc, shapes.geometric, arrows, shapes.symbols, shapes.callouts, matrix,fit, backgrounds}

\usepackage{rotating}
\usepackage{pdflscape}

\definecolor{darkWhite}{rgb}{0.94,0.94,0.94}
\definecolor{deepblue}{rgb}{0,0,0.5}
\definecolor{deepred}{rgb}{0.6,0,0}
\definecolor{deepgreen}{rgb}{0,0.5,0}
\definecolor{deeppurple}{rgb}{0.38,0.18,0.42}
\definecolor{achro_beige}{RGB}{219,216,199}
\definecolor{achro_orange}{RGB}{202,163,134}
\definecolor{achro_red}{RGB}{133,74,76}
\definecolor{achro_blue}{RGB}{68,119,148}
\definecolor{achro_black}{RGB}{48,49,54}
\definecolor{detour_orange}{HTML}{D55E00}
\definecolor{direct_blue}{HTML}{56B4E9}

\def\tsc#1{\csdef{#1}{\textsc{\lowercase{#1}}\xspace}}
\tsc{WGM}
\tsc{QE}

\newcommand{\nbdataset}{\ensuremath{50}}
\newcommand{\nbfeature}{\ensuremath{56}}

\providecommand{\github}{\texttt{https://github.com/dchagn0n/scratch.git}}
\providecommand{\tagg}{\texttt{thesis-v3}}
\providecommand{\commit}{\texttt{b3d7a15772d351186727f1fc48d68af8d22b2aa4}}

\theoremstyle{thmstyleone}%
\theoremstyle{thmstyletwo}%

\theoremstyle{thmstylethree}%

\begin{document}

\title[Delay-Based Detection of Covert Detours for Network Path Validation]{Delay-Based Detection of Covert Detours for Network Path Validation}


\author[1]{\fnm{Dorine} \sur{Chagnon}\orcid{0009-0007-1369-2770}}\email{dorine.chagnon@doctorant.uca.fr}

\author*[1]{\fnm{Gérard} \sur{Chalhoub}\orcid{0000-0003-1687-598X}}\email{gerard.chalhoub@uca.fr}


\author*[2]{\fnm{Kevin} \sur{Thiry-Atighehchi}\orcid{0000-0003-0042-8771}}\email{kevin.thiry@ecole-air.fr}


\affil[1]{\orgdiv{LIMOS}, \orgname{Université Clermont Auvergne, CNRS}, \orgaddress{
\postcode{63178}, \city{Aubière}, \country{France}}}

\affil[2]{\orgdiv{CRéA}, \orgname{École de l'Air et de l'Espace}, \orgaddress{
\postcode{13661}, \city{Salon Air}, \country{France}}}



\abstract{Path-validation protocols authenticate that packets traverse a specified sequence of routers, but they do not prove the absence of detours. To help detect timing anomalies that may indicate covert detours, most designs embed timestamps in path-validation proofs, and current specifications prescribe checking a trusted delay derived from these timestamps against a threshold, yet there is no analysis of how well such thresholding detects covert detours. We present the first study that evaluates machine learning and deep learning methods for timing-based detour detection. Our approach uses authenticated one-way delays measured at trusted endpoints, together with classification models calibrated for each attested path segment and features that capture delay tails and temporal dependence. To support reproducible evaluation, we construct a labeled dataset from \textsf{ns-3} simulations parameterized by path length, detour length, and cross-traffic volatility, and we systematically benchmark a suite of methods, including logistic regression, SVM, and deep autoencoders, against a summary-statistics baseline.}

\keywords{Network security, Path Validation, Detour attacks, ns-3 Simulation, Machine Learning}



\maketitle

\artnote{
\bmhead{Acknowledgements}
The authors acknowledge the support of the Chaire de confiance numérique (12LIMO11LIMOS on FCA) of the Clermont Auvergne University Foundation.
}
\section{Introduction}
\label{sec:intro}

The Internet's control and data planes let packets reach a destination but offer few assurances about where, and in what order, those packets traveled. Path validation addresses this gap by letting endpoints enforce and cryptographically verify that packets traverse a specified sequence of routers. The path is embedded in the packet header, and each on-path node appends or updates a verifiable token that downstream nodes check before forwarding. The guarantee is topological, that is no unauthorized insertion, omission, or reordering of on-path routers, while forwarding stays in the data plane. Two surveys consolidate this topic~\cite{bu_unveiling_2020,chagnon_survey_2025}.

Hardening the control plane with RPKI for origin validation and BGPsec, which attaches per-AS (Autonomous System) digital signatures to the advertised AS-path, reduces invalid route announcements and AS-path tampering~\cite{lepinski_infrastructure_2012,rfc9582,Chung2019IMC,Li2019BGPsecNet}, but it does not bind the actual data-plane path taken by packets. Path validation complements these mechanisms with per-packet cryptographic proofs of logical traversal at the forwarding layer~\cite{kim_lightweight_2014,legner_epic_2020,he_symphony_2024}.

These guarantees cover the ordered presence of on-path routers, not how packets move between successive hops, and standard tools such as traceroute often miss routers inside MPLS or IP tunnels~\cite{Donnet2012MPLSCCR,Vanaubel2017IMC}. This blind spot enables hidden detours, that is forwarding deviations that preserve the authenticated logical path while altering geography or delay~\cite{Vanaubel2017IMC}. Invisible tunnels arise in ordinary MPLS operation, where traffic is carried between non-adjacent routers and re-injected downstream, so intermediate hops remain unobservable. This behavior is typically benign, but the same mechanism can be abused by colluding routers or ASes that relay traffic through a tunnel, which lengthens the forwarding path or sidesteps the intended infrastructure while control-plane evidence still verifies~\cite{Vanaubel2019TNT,Hu2003Leashes,Li2014SENT,Li2015TDSC}. Detection remains difficult as long as the extra hops stay inside the tunnel and packets are not visibly modified~\cite{Donnet2012MPLSCCR}.

Undetected detours have concrete operational and policy impacts. They jeopardize Service Level Agreement (SLA) commitments when traffic silently leaves contracted backbones~\cite{mef104,shah2016towards}, they undermine service-function chaining, which requires an ordered set of service functions~\cite{Bhamare2016SFC,rfc8300}, and they raise regulatory and sovereignty concerns when traffic transits restricted jurisdictions~\cite{Edmundson2016SIGCOMMPoster,Edmundson2016Detours,Obar2013Boomerang}.

Most path validation protocols embed timestamps in their proof~\cite{bu_unveiling_2020,sengupta_servnet_2022,cai_source_2016,yang_i_2020,wu_enabling_2018,he_hummingbird_2023,he_symphony_2024,naous_verifying_2011,kim_lightweight_2014,legner_epic_2020,sengupta_privacy-preserving_2020}, yielding a timing indicator that specifications prescribe comparing to a threshold. Yet, to our knowledge, there is no systematic analysis of how such thresholding performs against covert detours. The only thresholded tests we are aware of in practice come from distance-bounding protocols~\cite{ArfaouiAGT21,ArfaouiAGT22}, which bound round-trip time (RTT) rather than one-way delay and do not assume an attested path, so they cannot localize an anomaly to a specific segment (Section~\ref{para:relatedwork3}). To close this gap, we quantify the effectiveness of simple thresholding and benchmark it against machine-learning and deep-learning detectors under realistic variability. The evaluation is offline. Trusted endpoints produce authenticated one-way delay measurements, which are grouped into flows and scored by a detector calibrated for the considered path. The output is a statistical warning rather than a cryptographic proof of a detour, and a complete operational detection and response system is left for future work.

\subsection{Contributions}
With the lack of real-life data and difficulties related to generating them, we ground our study in \textsf{ns-3}, which provides packet-level timing on wired point-to-point links with byte-accurate serialization, explicit per-link propagation, and Linux-like queueing~\cite{Ns3PointToPoint,noauthor_queues_nodate}. Unidirectional UDP flows and fixed seeds make the measured delays reproducible and free of congestion-control artifacts (Section~\ref{sec:implementation}).
We make the following contributions:

\begin{enumerate}
\item \textbf{Dataset and reproducible pipeline.}
We construct a dataset of \emph{one-way delay} traces generated in \textsf{ns-3} and make available the complete pipeline that reproduces every result, from the topology generators to the evaluation splits, with fixed seeds and configuration files.

\item \textbf{Selecting timing features.}
We construct a feature set computed per flow on authenticated end-to-end one-way delays. Detours lengthen paths and add queues traversal, which raises typical delays, thickens upper tails, and alters short-term dependence. No single statistic captures these effects at once, so we combine complementary families.

\item \textbf{Comparative benchmarking across regimes.} 
We evaluate a broad suite of detectors under a unified protocol, including large-margin methods (\textit{e.g.} SVM), regression (\textit{e.g.} logistic regression), and deep autoencoders, and we compare them to a summary-statistics baseline that uses thresholds as simple delay indicators.
\end{enumerate}

\subsection{Related work}
\label{para:relatedwork3}

Shah \textit{et al.}~\cite{shah2016towards} detect international BGP routing detours, where traffic originating and terminating within the same country temporarily leaves national boundaries. They map prefixes and infrastructure to countries, which turns AS geolocation into a systematic detour criterion, and they show that detours are widespread but unevenly distributed. A small number of networks and prefixes account for the majority of incidents, most of which last less than 72 hours.

Boldyreva and Lychev~\cite{boldyreva_provable_2012} proposed FS-BGP, an extension of S-BGP that uses certified link attestations to verify the validity of consecutive AS relationships in an advertised route, which prevents fictitious adjacencies introduced by colluding non-neighboring ASes. Its guarantees concern the control plane, and the authors explicitly distinguish route validity from data-plane accountability, so a forwarding detour can remain hidden while the authenticated AS path stays unchanged.

Del Fiore \textit{et al.}~\cite{del2021art} study \emph{forwarding detours} (FDs) within a single autonomous system, where traffic deviates from the best IGP (Interior Gateway Protocol) path between ASBRs (AS Border Routers). These are not malicious and stem from FIB (Forwarding Information Base) limits, prefix aggregation, default routes, or misconfigurations. Their traceroute-based data-plane method separates prefix-based mechanisms, such as per-prefix load balancing and traffic engineering, from true FDs, and observes FDs in 25 of the 54 ASes studied.

Arfaoui \textit{et al.}~\cite{ArfaouiAGT21,ArfaouiAGT22} adapt distance bounding to long-distance wide-area Internet paths. The sender emits a short burst of numbered packets, the receiver answers each one with an unpredictable single bit and finally signs a digest binding the round identifiers to the replies, which prevents replay and forces any relay to guess future bits. The sender then compares the fresh per-packet RTT values with a baseline learned offline, through a mean-drift rule in the conference version and a positional rule in the journal version~\cite{ArfaouiAGT22}, which counts how many RTTs exceed a reference threshold.

Two differences separate that approach from ours. RTT-based analysis is inherently ambiguous, since the forward and the reverse detour cannot be told apart and two detours may mask each other while the overall RTT stays unchanged. Their decision engine also relies on a mean or centile shift against a reference distribution, whereas our richer feature set still classifies correctly when a fast relay keeps the basic RTT statistics close to the baseline. Moreover, they classify relays without conditioning the decision on a fixed path, so a route change caused by load balancing or a transient routing event can yield false positives that a path-conditioned detector avoids.

\subsection{System and Threat Model} In our trust model the sender and the receiver are trusted endpoints. The source needs no separate treatment, since it is the source that selects and propagates the path that the on-path routers then validate, so validating a path chosen by an untrustworthy source is the same problem as validating one chosen by a trustworthy source. The destination is different, because it is the entity that decides whether the path is valid, based on the proofs collected along the route. An untrustworthy destination could accept or reject a path arbitrarily, and, since the one-way delay of a packet is obtained
from its transmission and reception timestamps,
it could also manipulate its local clock or falsify
the arrival timestamp. Reliable path validation and accurate detour detection both require a trustworthy destination.

The two endpoints authenticate their send and receive times, so origin and integrity can be verified before the two values are combined into the end-to-end delay. We use this authenticated delay to detect detours in general, and, when it is combined with path validation, it provides additional evidence that reveals hidden detours along an established path segment. In simulation, all nodes advance on a common time base, so the measured delay reflects only the path and the characteristics of the network infrastructure.

Path validation ensures that packets traverse the established forwarding path, \textit{i.e.} a sequence of designated nodes in a specified order, but it does not rule out transit through unauthorized or hidden relays outside this path. To address this limitation, the endpoints classify the measured one-way delay with ML-based detectors calibrated for that specific segment, which reduces ambiguity and tightens the decision boundary.

\section{System Model and Detection Methodology}\label{section:preliminaries}

\subsection{Network Delay Model}
\label{subsec:delaymodel}
The end-to-end delay of a packet is the sum, over every hop, of four per-node components: \emph{processing}, \emph{queuing}, \emph{transmission}, and \emph{propagation}. Processing time is the time to parse headers, make the forwarding decision, and place the packet in the egress queue. Queuing time is the wait in that queue before service. 
For a given packet, transmission time is the serialization time
$t_{\mathrm{ser},h}=L_h/R_h$,
where $L_h$ is the packet length (in bits) on hop $h$
and $R_h$ is the transmission rate (in bits/s) of
the corresponding link.
Propagation time is the signal travel time
$t_{\mathrm{prop},h}=d_h/v_h$,
where $d_h$ is the physical length of the link
and $v_h$ its propagation speed.
The total delay on hop $h$ is
$
D_{\mathrm{hop},h}
=
t_{\mathrm{proc},h}
+
t_{\mathrm{queue},h}
+
t_{\mathrm{ser},h}
+
t_{\mathrm{prop},h},
$
and the end-to-end delay is
$
D_{\mathrm{e2e}}
=
\sum_{h=1}^{H} D_{\mathrm{hop},h},
$
where $h$ indexes the traversed hops and $H$
denotes their total number.

For queuing, we use a single-server FIFO abstraction at each egress interface. Buffers are finite but sized large enough that packets are not dropped, so drops do not confound the delay measurements, which Section~\ref{sec:implementation} verifies. The network is not uncongested for all that, since queue occupancy still ranges from empty to heavily backlogged depending on the offered load, and it is against this variation that the effect of detours must be isolated. Each source alternates between an \emph{On} state of constant duration $T_{\mathrm{on}}$, during which it offers packets back to back at its configured rate $R_{\mathrm{src}}$, and an \emph{Off} state of exponentially distributed duration with mean $T_{\mathrm{off}}$. 
Service is provided by the link at an effective packet service rate $\mu \approx R/\bar{L}$, expressed in packets/s, where $R$ is the link rate in bits/s and $\bar{L}$ is the average packet length in bits.
Queueing behaviour is generated by the packet-level discrete-event engine of \textsf{ns-3}, so these parameters configure the simulation rather than impose a closed-form queueing approximation, and transmission times follow the actual packet lengths and link rates, which yields byte-accurate serialization as on real interfaces.

\subsection{Features Description}
\label{subsubsec:featuredescription}

We consider a set of complementary timing features rather than relying solely on a shift in mean delay, since a covert detour may affect packet timing in several distinct ways. Additional hops introduce propagation delays and potentially further queueing, which can increase typical delays, modify their dispersion and distributional shape, and alter short-term fluctuations and temporal dependencies. In particular, intermittent congestion may produce pronounced delay spikes and heavier upper tails, while packet-to-packet variations may remain informative even when congestion obscures the mean-delay shift. To capture these complementary effects, we consider 56 candidate features organised into thirteen families and four categories, as summarised in Table~\ref{tab:features-manual-families}. 
Their formal definitions and implementation conventions are provided in supplementary material on the git repository{\footnote{\github, tag \tagg ~(commit \commit), in files \texttt{supplementary/feature\_description.pdf} and \texttt{ninth/variation\_generator\_function\_optimized.R}.}}. Throughout the feature description, packets within
a measurement window are indexed in transmission
order by $i\in\{1,\ldots,n\}$, where $n$ denotes
the number of packets in the window.
We denote by $t_i^{\mathrm{tx}}$ and
$t_i^{\mathrm{rx}}$ the transmission and reception
timestamps of packet $i$, respectively.
Its measured one-way delay is
$\mathrm{delay}_i =
t_i^{\mathrm{rx}}-t_i^{\mathrm{tx}}$.

\begin{landscape}

\begin{table*}[t]
\caption{The 56 candidate features grouped into four categories and thirteen a-priori families. Each family gathers estimators of the same conceptual quantity (Section~\ref{subsubsec:featuredescription}).}
\label{tab:features-manual-families}

\footnotesize
\setlength{\tabcolsep}{4pt}
\renewcommand{\arraystretch}{1.2}

\newcolumntype{Z}{@{}
    >{\raggedright\arraybackslash}p{2.2cm}
    r
    >{\raggedright\arraybackslash}p{5.1cm}
    >{\raggedright\arraybackslash}p{7.9cm}
@{}}
\resizebox{\linewidth}{!}{
\begin{tabular}{@{}c@{\hspace{4pt}}l@{}}
\toprule

& \begin{tabular}[c]{Z}
\textbf{Family} & \textbf{Count} & \textbf{Measured quantity}
& \textbf{Features}\\
\end{tabular}\\

\midrule


\rotatebox[origin=c]{90}{%
    \scriptsize\shortstack{Delay\\distribution}} &

\begin{tabular}[c]{Z}
Central tendency & 3 & Location of the delay distribution
& \textsf{fmedian\_delay}, \textsf{fmean\_delay},
  \textsf{fmeanTRIM10\_delay}\\

Dispersion & 5 & Absolute and relative delay variability
& \textsf{fmad\_delay}, \textsf{fsd\_delay},
  \textsf{fvar\_delay}, \textsf{fCV\_delay},
  \textsf{fsderror\_delay}\\

Quantiles & 10 & Extremes and spread of the delay distribution
& \textsf{fQ01\_delay}, \textsf{fQ005\_delay},
  \textsf{fFstQ\_delay}, \textsf{fTrdQ\_delay},
  \textsf{fQ09\_delay}, \textsf{fQ095\_delay},
  \textsf{fIQR\_delay}, \textsf{fmin\_delay},
  \textsf{fmax\_delay}, \textsf{fminmax\_delay}\\

Shape & 2 & Asymmetry and tail weight of the distribution
& \textsf{fskew\_delay}, \textsf{fkurtosis\_delay}\\
\end{tabular}\\

\cmidrule(lr){2-2}


\rotatebox[origin=c]{90}{%
    \scriptsize\shortstack{Temporal\\dynamics}} &

\begin{tabular}[c]{Z}
Jitter & 5 & Packet-to-packet delay variation
& \textsf{fsd\_diff\_delay}, \textsf{fMASD\_delay},
  \textsf{fRMSJ\_delay}, \textsf{fIPDV\_neg\_delay},
  \textsf{fIPDV\_pos\_delay}\\

Auto-correlation & 10 & Temporal memory of the delay process
& \textsf{facf\_lag0}, \textsf{facf\_lag1},
  \textsf{facf\_lag2}, \textsf{facf\_lag3},
  \textsf{facf\_lag4}, \textsf{facf\_lag5},
  \textsf{facf\_lag6}, \textsf{facf\_lag7},
  \textsf{facf\_lag8}, \textsf{fACF\_sum}\\

Trends & 3 & Within-flow drift and level shifts
& \textsf{fCUSUM\_max}, \textsf{fearly\_diff},
  \textsf{fslope\_t}\\

Spectral & 2 & Frequency content of delay variations
& \textsf{fSpec\_entropy}, \textsf{fSpec\_peak\_freq}\\
\end{tabular}\\

\cmidrule(lr){2-2}


\rotatebox[origin=c]{90}{%
    \scriptsize\shortstack{Flow\\features}} &

\begin{tabular}[c]{Z}
Regression & 5 & Delay to packet-size relationship
& \textsf{alpha\_hat}, \textsf{beta\_hat},
  \textsf{r2}, \textsf{rho\_tilde},
  \textsf{sigma\_eps}\\

Flow-level & 3 & Duration and throughput of the flow
& \textsf{delay}, \textsf{flow\_size},
  \textsf{lambda\_hat}\\

Queue metrics & 2 & Active-transit fraction and run length
& \textsf{duty}, \textsf{run\_max}\\
\end{tabular}\\

\cmidrule(lr){2-2}


\rotatebox[origin=c]{90}{%
    \scriptsize\shortstack{Reference\\and context}} &

\begin{tabular}[c]{Z}
Baseline deviation & 4 & Shift from the benign training reference
& \textsf{d\_alpha}, \textsf{d\_beta},
  \textsf{d\_cv}, \textsf{d\_masd}\\

Temporal & 2 & Position of the flow within the simulation
& \textsf{t\_end}, \textsf{t\_start}\\
\end{tabular}\\

\bottomrule
\end{tabular}
}
\end{table*}
\end{landscape}

The \emph{delay distribution} features characterise the location, dispersion, quantiles, and shape of the observed one-way delays, including their asymmetry and tail behaviour. The \emph{temporal dynamics} features capture packet-to-packet delay variations, their persistence through autocorrelation, and slower trends or recurring patterns through drift and spectral analysis. The \emph{flow-related features} provide complementary information on flow properties and the relationship between packet size and delay. 
In particular, \texttt{t\_start} and \texttt{t\_end}
denote the first packet transmission timestamp and
the last packet reception timestamp within a
measurement window, respectively.
The flow-level feature
$\texttt{delay}=\texttt{t\_end}-\texttt{t\_start}$
therefore measures the duration of the window,
rather than the delay of an individual packet.
The feature \texttt{lambda\_hat} provides a
packet-rate indicator derived from this duration.
Finally, the \emph{reference and context} features include temporal information and four baseline deviations, each obtained by subtracting the median of the corresponding feature over benign training flows. Most features are computed from the one-way delays of a flow of $n$ packets, while others also rely on endpoint timestamps or flow metadata.

Two endpoint-derived features deserve particular attention. For each packet $i$, the interval $[t_{i}^{\mathrm{tx}},t_{i}^{\mathrm{rx}}]$ represents the time during which the packet is in transit. Merging these intervals identifies periods during which at least one packet is in flight. The feature \textsf{duty} derives an activity indicator from the cumulative duration of these periods, whereas \textsf{run\_max} records the longest uninterrupted period. These metrics serve as indirect proxies for congestion-related timing effects rather than direct measurements of router queue occupancy. Both are computed exclusively from timestamps available at the trusted endpoints, without requiring access to the internal state of intermediate routers.
~\\

\noindent
\textbf{Detour Signal and Delay Variability.}
\label{para:snr}
Detecting a covert detour from delay measurements is a signal-to-noise problem. We interpret the detection SNR as the ratio between the inter-class delay gap and the intra-class delay dispersion, with larger values indicating easier detection. The signal corresponds to the delay offset between direct and detoured flows, whereas the noise reflects the variability of delays within each class, mainly induced by queueing. In our simulations, the three experimental parameters influence this ratio differently. Increasing the detour length adds propagation delay and potentially further queueing, so the inter-class delay gap is expected to grow approximately with the number of additional routers under our homogeneous network assumptions, although its variability may also increase. Increasing the legitimate path length introduces additional sources of queueing variability affecting both classes, while leaving the extra propagation delay induced by the detour approximately unchanged. Finally, increasing the parasite traffic rate modifies queueing delays and their variability, potentially affecting both the signal and the noise. Their combined influence determines the difficulty of distinguishing direct from detoured flows and provides a framework for interpreting the results in Section~\ref{section:results}.
~\\


\noindent
\textbf{Flow construction and window size.}
Packets are grouped into consecutive, non-overlapping windows of exactly nine packets. Any incomplete window remaining at the end of a capture is discarded. This choice balances detection speed, experimental cost, and statistical reliability. Short windows enable early detection and yield more labelled examples from a fixed simulation budget, but may reduce the reliability of higher-order statistics. We therefore use nine packets as a practical compromise rather than an optimal window size.


\subsection{	Clock Synchronization and Timestamp Authentication}
\label{subsec:clocksync}
We assume perfectly synchronized clocks and do not budget residual offsets, because practical designs keep the inter-host offset below 1 ms between distant sites. An operator can either carry time traffic in a strict low-latency class and discipline site-local relays with PTP (Precision Time Protocol) and hardware timestamping, which field results on research and carrier backbones report to give sub-millisecond and often sub-microsecond offsets~\cite{ornl-esnet-ptp,ieee1588-2019,itu-g8275-1}, or rely on an on-site reference such as a GNSS-disciplined oscillator and distribute time only on the LAN, which reaches sub-microsecond alignment within a site~\cite{itu-g8272}. We therefore treat clock uncertainty as negligible relative to network dynamics.

In the intended deployment, each trusted endpoint timestamps packets at its own network interface, with hardware timestamping where available, recording the emission instant $t_i^{\mathrm{tx}}$ at the source and the reception instant $t_i^{\mathrm{rx}}$ at the destination. Each endpoint binds its timestamp to a digest of the packet and protects the pair with a MAC under a shared key or with a digital signature. The verifier checks the authenticity and integrity of both timestamps before computing $\mathrm{delay}_i = t_i^{\mathrm{rx}} - t_i^{\mathrm{tx}}$, so that an on-path adversary cannot forge or alter them undetectably. In the simulations the timestamps are read directly from the simulator traces and are therefore exact, the authentication layer belonging to the trust model rather than to the simulated implementation.

\subsection{Flow Model and Measurement Windows}

A network flow is a sequence of packets transmitted from a source to a destination~\cite{carpenter_ipv6_2004} that share the same five-tuple, namely the source and destination IP addresses, the source and destination ports, and the transport-layer protocol, and therefore belong to the same session or media stream. Its size is the number of packets it contains.

When a flow is diverted, all of its packets follow the detour. This whole-flow assumption excludes intermittent and selective detours, where an adversary would divert only a subset of the packets or alternate between the two paths over time. Such strategies would dilute the timing signal within a measurement window and are left for future work.

For classification, we consider measurement windows of $n$ consecutive packets, each yielding one feature vector. These windows do not necessarily contain all packets of a network flow. This approach enables early detection without waiting for the entire network flow to complete, while capturing packet-to-packet variations in one-way delay.

\section{Experimental Methodology} \label{sec:implementation}
The modelling assumptions and simulation parameters used throughout this paper are summarised in Table~\ref{tab:assumptions}. The pipeline runs in three stages, namely the network simulation in \textsf{ns-3}, the preprocessing of the simulation output into CSV files in Python, and the analysis in R. 
Simulation is used because it lets the network parameters be manipulated in a controlled and reproducible way, which is difficult to achieve on real infrastructure, and because repeating each configuration on a large scale is what makes the results statistically meaningful.
~\\

\begin{table}
\centering
\caption{Summary of the modelling assumptions and simulation parameters used throughout this paper.}
\label{tab:assumptions}
\small
\begin{tabular}{p{5.0cm} p{8cm}} 
\toprule
\textbf{Assumption / parameter} & \textbf{Value or statement} \\
\midrule
Routing & Fully static. Deterministic path per flow. \\
Endpoints & Trusted. Clocks synchronized (offsets negligible, Section~\ref{subsec:clocksync}). \\
Flow diversion & Whole flow diverted the same way (no selective detour). \\
Transport protocol & UDP only (no congestion control). \\
Packet departures & On-Off source: constant-duration bursts at link rate, exponential silent gaps (mean $0.5$ s by default) \\
Packet size & Fixed: $1500$~bytes (MTU). \\
Packet losses & None for the packets of interest in the retained runs. \\
Queues & Per-interface FIFO, capacity $3000$~packets. \\
Propagation delay & Fixed \SI{5}{ms} per link. \\
Link capacity & \SI{120}{Mbps} on every link. \\
Source ($A_0$) mean rate & \SI{10}{Mbps}. \\
Parasite mean rate & \SIrange{1}{240}{Mbps} (constant regime). Target \SIrange{1}{160}{Mbps} (variable regime). \\
Direct-path length & $4$–$14$ routers, endpoints included. \\
Detour length & $1$–$10$ additional on-detour routers. \\
Run duration & \SI{60}{s}. \\
Runs per scenario & \nbdataset~independent seeds. \\
Measurement window size & $9$ (default) 
packets. Non-overlapping windows. \\
Proportion of detoured flows & $10\,\%$. \\
\bottomrule
\end{tabular}
\end{table}

\noindent
\textbf{Operational perspective.} 
Although all the experiments below are conducted offline, the pipeline mirrors the stages of a potential operational detector. The trusted endpoints continuously timestamp and authenticate the packets of the monitored path (Section~\ref{subsec:clocksync}), the receiver groups the authenticated one-way delays into consecutive nine-packet windows and computes the feature vector of Section~\ref{subsubsec:featuredescription}, and a classifier calibrated offline for the considered path scores each window. A window flagged as anomalous raises a statistical warning that an operator or an automated policy can confirm, for instance by triggering a cryptographic path-validation exchange or an out-of-band route audit. Model training itself remains offline in this work.

\subsection{Network Simulation}

The network simulation is written in C++ with the Network Simulator-3 (\textsf{ns-3}) software, version 3.45, which Campanile \textit{et al.}~\cite{campanile_computer_2020} review as a reliable simulator for wired networks thanks to its detailed protocol and device models. The complete simulation, preprocessing and analysis code, the exact build environment and the commands used to reproduce every experiment are available in the companion repository.\footnote{\github, tag \tagg (commit \commit). 
}

\begin{figure}
 \centering
     \includegraphics[width=0.65\columnwidth]{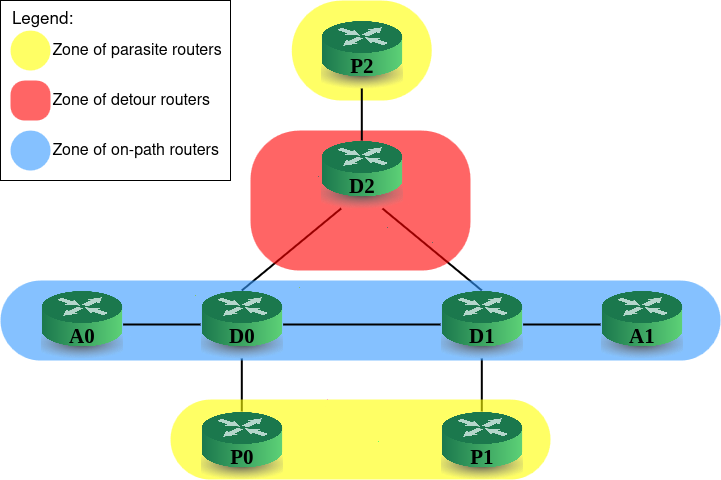}
  \caption{Smallest network architectures used for the detour attack simulations.}
  \label{fig:basic_network}
 \end{figure}

The topology models a simplified transit network organised into three hierarchical tiers, namely access, distribution and backbone. The smallest configuration, shown in Figure~\ref{fig:basic_network}, has eight routers, that is two endpoints ($A_0$, $A_1$) as access routers, three intermediates ($D_0$, $D_1$, $D_2$) in the distribution layer, and three external nodes ($P_0$, $P_1$, $P_2$) that generate parasite packets. Routers can be added on the direct path or on the detour portion. The external routers emulate a backbone carrying several routes that cross our path of interest, and their sending rate, called the parasite rate, controls the congestion level. Two kinds of rates must be distinguished. Each point-to-point link has a transmission capacity of \SI{120}{Mbps}, the \textsf{ns-3} \texttt{DataRate} attribute of the link. Independently of this capacity, the application at the source router $A_0$ generates traffic at a mean rate of \SI{10}{Mbps}, and each external source $P_i$ generates parasite traffic at the configured mean parasite rate, swept from \SI{1}{Mbps} to \SI{240}{Mbps}, that is up to twice the link capacity. Queues at a given interface start to build up when the aggregate offered load approaches the \SI{120}{Mbps} capacity of the outgoing link, which is why detection difficulty peaks around this value in Section~\ref{section:results}.
~\\

\noindent
\textbf{Parameter definitions.}
Throughout this paper, the \emph{direct-path length} is the number of routers on the direct route from $A_0$ to $A_1$, endpoints included, four in the basic network of Figure~\ref{fig:basic_network}, and it is varied by inserting additional on-path routers ($A_2$, $A_{3+}$). 
The \emph{detour length}, denoted by $N$, is the
number of additional routers traversed between
$D_0$ and $D_1$, excluding these two shared
routers. In the basic network, $N=1$, with
$D_2$ being the additional router.
Path lengths and detour lengths are expressed
as router counts, whereas the hop count $H$
introduced in Section~\ref{subsec:delaymodel} refers to the
number of traversed links.
The \emph{parasite rate} is the mean application-level sending rate of each external source $P_i$.

Routing is entirely static, which gives deterministic control over the path taken by each flow. Two distinct IP subnets are assigned to the interfaces of $A_1$ on the direct and the detour sides, so that each distribution router forwards packets according to their destination address. Packets destined for the direct-side subnet are routed via $D_0 \to D_1$, the legitimate route, and packets destined for the detour-side subnet via $D_0 \to D_2 \to \cdots \to D_1$, the route taken under a detour attack. This subnet-based mechanism implements the detour attack, in which the attacker, having compromised the routing tables of $D_0$, redirects selected flows to the detour path without modifying the packets themselves. The dual-subnet construction is purely an implementation device, since static routing in \textsf{ns-3} forwards packets according to their destination address, and assigning two subnets to $A_1$ is the simplest way to obtain deterministic per-flow control over which packets follow which path.

The implementation accepts any transport protocol available in \textsf{ns-3}, but all experiments reported here use UDP flows, in order to avoid the congestion-control mechanism of TCP, which feedback loop would react to the very delays under study. Each UDP source, whether a flow of interest or a parasite source, is an \texttt{ns3::OnOffApplication} following the On-Off process of Section~\ref{subsec:delaymodel}, with $T_{\mathrm{on}}$ and $T_{\mathrm{off}}$ sharing the same configurable parameter, \SI{0.5}{s} by default, so that each source is active half of the time on average. Within an On period, consecutive packets are spaced by the constant serialization interval $L/\texttt{DataRate}$, which gives \SI{1.2}{ms} for the $1500$-byte packets of the source of interest at \SI{10}{Mbps}, the exponential distribution governing only the silent gaps between bursts. A FIFO queue of $3000$ packets is attached to each interface of each node, and in \textsf{ns-3} each interface holds its own independent transmission queue, so a node such as $D_0$ maintains one queue for the direct link and one for the detour link, with no global scheduling policy across interfaces.

Each link is given a fixed propagation delay of \SI{5}{ms}, which limits the number of varying parameters and isolates the effect of the detour length on detection performance, while background traffic and queueing still introduce variability and partial overlap between diverted and non-diverted flows. Broader evaluations with heterogeneous propagation delays are left for future work.
~\\

\noindent
\textbf{Variable-Rate Parasite Traffic Model.}
\label{sec:variable_rate_model}
\begin{figure}
    \centering
    \begin{tikzpicture}[
        node distance=0.5cm and 0.45cm,
        stage/.style={
            draw=blue!40,
            rounded corners=3pt,
            minimum width=2.4cm,
            minimum height=1.2cm,
            align=center,
            font=\small,
            fill=blue!4
        },
        arr/.style={-{Stealth[length=4pt]}, thick, blue!60},
    ]
        \node[stage] (A)
            {\textbf{A} -- Random signal\\with memory (AR(1))};
            
        \node[stage, right=of A] (B)
            {\textbf{B} -- Mapping to\\a rate (Gaussian CDF)};
            
        \node[stage, right=of B] (C)
            {\textbf{C} -- Low-pass\\filtering};
            
        \node[stage, below=0.8cm of C] (D)
            {\textbf{D} -- Local mean and\\
             standard deviation\\(EWMA)};
            
        \node[stage, left=of D] (E)
            {\textbf{E} -- Normalisation\\and bounding};
            
        \node[stage, left=of E] (F)
            {\textbf{F} -- Mapping to\\target rate (tanh)};
            
        \node[stage, below=0.8cm of E,
              fill=gray!6, draw=gray!40] (G)
            {UDP packet generation\\(token bucket)};

        \draw[arr] (A) -- (B);
        \draw[arr] (B) -- (C);
        \draw[arr] (C) -- (D);
        \draw[arr] (D) -- (E);
        \draw[arr] (E) -- (F);
        \draw[arr] (F) |- (G);
        \draw[arr] (G.east) -- ++(1.0,0)
            node[right, font=\small] {Network};
    \end{tikzpicture}
    \caption{Variable-rate parasite traffic generation pipeline.}
    \label{fig:ar1_pipeline}
\end{figure}
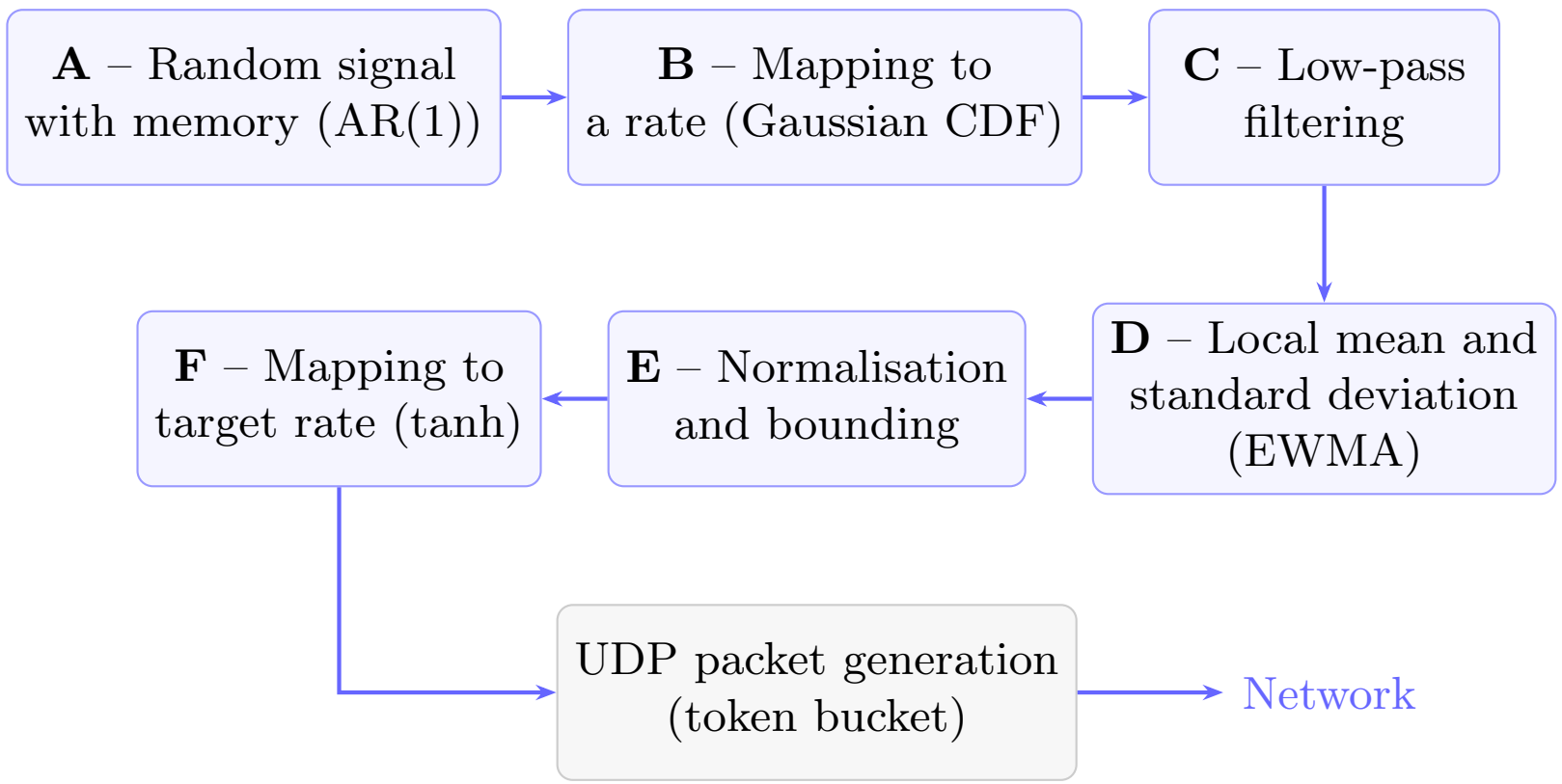
In the simulation described above, the On-Off parameters of the
parasite sources remain fixed throughout each run. We refer to
this setting as the \emph{constant-rate regime}, even though
each source alternates between transmission at a fixed rate
(the \texttt{DataRate} attribute in ns-3) and inactivity.
Since the mean load itself fluctuates in operational networks,
we introduce a \emph{variable-rate regime}, replacing each
parasite source with a custom ns-3 application whose target
sending rate evolves over time. The topology and routing remain
unchanged, allowing comparison under the same network
configuration.

To generate alternating periods of low and high activity
without abrupt rate variations, the application periodically
computes a target rate through the six stages illustrated in
Figure~\ref{fig:ar1_pipeline}.
A first-order autoregressive process (AR(1)) generates a
temporally correlated random signal (A), which the Gaussian
cumulative distribution function maps to a bounded range of
rates (B). A cascade of low-pass filters attenuates rapid
fluctuations while preserving slower trends (C).
Exponentially weighted moving averages estimate the local
mean and standard deviation of the filtered signal (D).
The deviation from the local mean is normalised by the local
standard deviation to account for recent variability, and
bounded to limit extreme values (E). A sigmoid based on the
hyperbolic tangent function then smoothly maps this normalised
deviation to a bounded range of target sending rates (F).

A token bucket converts the target rate into UDP packet
transmissions by accumulating a byte credit proportional to
the current target rate. Packets are emitted whenever sufficient
credit is available, with unused credit carried over to the
next time step. This allows each source to follow its target
rate on average while producing short bursts.
Each parasite source runs an independent generator instance
with its own random number stream, allowing congestion episodes
to occur at different times across the network.
The complete specification of the traffic generator, including
its parameter settings and implementation, is available in
the companion repository{\footnote{\github, tag \tagg ~(commit \commit), in files \texttt{supplementary/variable\_rate\_model.pdf} and \texttt{twelveth/twelveth.cc}.}}.

The constant-rate regime is designed to assess the influence
of different load levels on detection performance, whereas
the variable-rate regime evaluates the robustness of detection
models under changing congestion conditions. In the former,
the configured parasite sending rate is systematically varied
across runs, up to \SI{240}{Mbps}. In the latter, the nominal
upper bound of \SI{160}{Mbps} was chosen so that, within a
single run, the target rate fluctuates above and below the
\SI{120}{Mbps} link capacity, allowing transitions between
uncongested and saturated conditions. Comparisons between
the two regimes in Section~\ref{section:results} are therefore
made at the level of congestion regimes rather than at equal
average loads. Consequently, these comparisons do not isolate
the effect of temporal load variability from that of the
mean load.

\subsection{Data Collection and Preprocessing}
\textsf{ns-3} provides two types of files containing the simulated packets, and Python scripts turn both into CSV files usable in R\footnote{The datasets produced for this paper are archived at DOI \href{https://doi.org/10.5281/zenodo.22079122}{\texttt{10.5281/zenodo.22079122}}~\cite{chagnon_2026_22079122}.}. The PCAP files provide the delay-related data and the trace files the queue and bandwidth-related data. The delays are computed from the PCAP timestamps recorded at the two endpoints. On the sending side, the timestamp is the instant $t_i^{\mathrm{tx}}$ at which the \texttt{NetDevice} of $A_0$ transmits the packet to the physical layer, that is after it has left the queue, and on the receiving side it is the instant $t_i^{\mathrm{rx}}$ at which the \texttt{NetDevice} of $A_1$ delivers it from the physical layer, so that $\textsf{delay}_i = t_i^{\mathrm{rx}} - t_i^{\mathrm{tx}}$. Packets are paired between the source and the destination captures positionally, by packet index within each path, which is exact here because the point-to-point links and the FIFO queues preserve packet order, and because a lost packet would break the alignment and be caught at preprocessing time. Two independent checks confirm that no such loss occurs over the retained runs, since the merge step verifies that the source and destination captures of the packets of interest contain the same number of packets, and the \textsf{ns-3} flow monitor, summed over all flows, reports no packet of interest dropped by the device queues. The delay measurements are therefore not confounded by losses.

A \emph{network scenario} is defined by the triplet (direct-path length, detour length, parasite-traffic configuration), where the last component specifies either a fixed rate or the variable-rate process described in Section~3.1. A \emph{run} is one $60$-second \textsf{ns-3} simulation of a scenario with a given random seed, and a \emph{dataset} is the file of per-packet delays it produces. Each constant-rate scenario is simulated \nbdataset~times with distinct seeds, and each variable-rate scenario is likewise simulated \nbdataset~times. Thus, each performance result aggregates \nbdataset~datasets for the corresponding scenario. A run produces around $178\,848$~packets (median).

\subsection{Evaluation Protocol}\label{subsec:analysis}
The analysis is performed in R and browses all configurations by nested loops over the three simulation parameters of Table~\ref{tab:assumptions}, 
and the model. Detoured flows represent $10\%$ of the total, a deliberately small but not extreme value, consistent with the assumption that they are a minority of the traffic while still leaving enough detour examples in each run to train and evaluate the supervised models. The default measurement window size is $n=9$ packets. 

Within each dataset, the detoured class is obtained by drawing the required proportion of flows from the detour-path capture. Because both paths carry traffic during the whole simulation, detoured flows are interleaved with direct flows across the entire $60$-second window. 
Each dataset is then split temporally, the training set containing the first $70\%$ of the flows and the testing set the most recent $30\%$, so the class proportion is approximately preserved on both sides of the split, which at the default settings yields about $13\,900$ training flows, of which roughly $1\,390$ are detoured, and about $5\,960$ test flows, of which roughly $600$ are detoured. The split is performed independently within each run, so a model is trained on the first $70\%$ of a run and tested on the last $30\%$ of the same run, which measures the ability to predict the future of a partially observed execution. Generalisation to an entirely new execution is a stricter setting, which we approach through the cross-detour-length experiments of Section~\ref{section:results} and evaluate directly, on two scenarios, in Section~\ref{subsec:crossseed}. The \nbdataset{} datasets of a scenario differ only by the random seed, which changes the duration of the silent gaps between bursts, the routing being static and identical across runs. Each trained model is evaluated on every dataset separately, and the resulting $F_1$-scores are reported as the mean over the \nbdataset~runs of the scenario, the boxplots of Section~\ref{section:results} additionally showing the dispersion of the per-run scores around that mean.
~\\

\noindent
\textbf{Hyperparameter and threshold selection.} 
No separate validation set is used, and all selections rely exclusively on the training portion of each run. The baseline thresholds and the autoencoder alert thresholds are computed on the benign training flows only. The LASSO penalty of the logistic regression is selected by internal cross-validation within the training set, and the SVM hyperparameters were fixed a priori after preliminary trials and kept identical across all scenarios. The $30\%$ test portion is never used for any selection.


\section{Machine Learning Models}
\label{section:MLmodel_main}
Six models are used to analyse the simulated delays, in two categories, supervised and unsupervised. Table~\ref{tab:models_summary} summarises their inputs, their hyperparameters, their decision rule and the false-positive rate they actually achieve on the test flows. 
All models are implemented in R and every stochastic step uses a fixed seed ($1997$) for reproducibility.

\begin{landscape}
\begin{table*}[p]
\centering
\caption{Summary of the six detection models. The measured false-positive rate (FPR) is the median over the \nbdataset~runs of the reference scenario (path length $4$, $1$ on-detour router, \SI{120}{Mbps}, $9$-packet flows, $10\%$ detoured flows), with the interquartile range in brackets. 
Here, $p$ denotes the number of SVM input
features, $C$ the SVM regularisation
parameter, and $\gamma$ the RBF kernel
coefficient. For the autoencoders, $d$
denotes the input dimension. The quantity $\hat{\pi}$ denotes the
predicted probability of the detoured class.}
\label{tab:models_summary}
\footnotesize
\setlength{\tabcolsep}{4pt}
\resizebox{\linewidth}{!}{
\begin{tabular}{p{2.4cm} p{4.4cm} p{4.6cm} p{2.9cm} p{2.1cm}}
\toprule
\textbf{Model} & \textbf{Inputs and training data} & \textbf{Hyperparameters and selection} & \textbf{Decision threshold (nominal FPR)} & \textbf{Measured FPR (test)} \\
\midrule
\textsf{THRESHOLD} & Flow mean delay only. Benign flows only. No rescaling. & --- & mean delay $> Q95$ of benign ($\approx 5\%$) & $0.050$ [$0.030$–$0.077$] \\
\textsf{INTERVAL\_DELAY} & Flow mean delay only. Benign flows only. No rescaling. & --- & mean delay outside $[Q10,Q90]$ ($\approx 20\%$) & $0.145$ [$0.128$–$0.178$] \\
\textsf{SVM} & Candidate features incl.\ \text{t\_start}/\text{t\_end}, excl.\ baseline deviations. Both classes. Min-max $[0,1]$. & RBF kernel, $C=100$, $\gamma=1/p$, balanced class weights. $\gamma$: library default, $C$: trial and error on training flows. & sign of the decision function & $0.005$ [$0.001$–$0.009$] \\
\textsf{REGLOG} (LASSO) & Candidate features incl.\ baseline deviations, excl.\ \text{t\_start}/\text{t\_end}. Both classes. Internal standardisation. & $\ell_1$ penalty, $\lambda_{\mathrm{reg}}=\lambda_{\mathrm{1se}}$, observation weights. $\lambda_{\mathrm{reg}}$:
5-fold cross-validation. & $\hat{\pi} > 0.5$ & $0.012$ [$0.002$–$0.041$] \\
\textsf{DAE} & Candidate features incl.\ \text{t\_start}/\text{t\_end}, \textsf{duty}, \textsf{run\_max}. Benign flows only. Min-max $[0,1]$. & enc.\ $d{\to}12{\to}6$, dec.\ $6{\to}12{\to}d$, ReLU/sigmoid, noise $0.2$, Adam $10^{-3}$, $\le\!1000$ epochs. Architecture fixed a priori, early stopping (patience $10$). & recon.\ error $> Q90$ ($\approx 10\%$) & $0.035$ [$0.032$–$0.039$] \\
\textsf{VAE} & Same features as \textsf{DAE}. Benign flows only. Min-max $[0,1]$. & enc.\ $d{\to}(d/2{-}1){\to}2$, dec.\ $2{\to}(d/2{-}1){\to}d$, BCE${+}$KL (equal weight), Adam $10^{-3}$, $\le\!1000$ epochs. Architecture fixed a priori, early stopping (patience $10$). & recon.\ error $> Q90$ ($\approx 10\%$) & $0.033$ [$0.028$–$0.037$] \\
\bottomrule
\end{tabular}
}
\end{table*}
\end{landscape}

The two baselines are those of Arfaoui \textit{et al.}~\cite{ArfaouiAGT22,ArfaouiAGT21}. These models classify individual packets, whereas ours classify flows from their delay statistics, and both are trained on benign flows only. \texttt{THRESHOLD} corresponds to the journal version~\cite{ArfaouiAGT22} and compares the mean delay of each flow to the $95^{th}$ percentile ($Q95$) of the mean delays of the benign training flows, flagging as detoured any flow that exceeds it. \texttt{INTERVAL\_DELAY} corresponds to the conference version~\cite{ArfaouiAGT21} and flags a flow as detoured when its mean delay falls outside the interval bounded by the $10^{th}$ and the $90^{th}$ percentiles of the benign training flows.

For a sample $\mathcal{S}$ and $q\in[0,100]$,
we denote by $Q_q(\mathcal{S})$ its empirical
$q$th percentile.
The two supervised models are Support Vector Machines (SVM), which identify the hyperplane that best separates the two classes by maximising the separation between that hyperplane and the nearest points of each class, and $\ell_1$-penalised logistic regression (\texttt{REGLOG}), which predicts from a linear combination of the input features a probability of belonging to a given class, each coefficient indicating the effect of a feature on the likelihood of being an anomaly. 

The two unsupervised models are a Denoising Autoencoder (DAE) and a Variational Autoencoder (VAE). The DAE learns to reconstruct the clean features from inputs corrupted by additive Gaussian noise, which forces it to capture the underlying structure of benign flows rather than memorising surface details, and at inference time a flow for which the features cannot be faithfully reconstructed is flagged as an anomaly. The VAE extends it with a probabilistic latent representation, its encoder outputting the mean and log-variance of a Gaussian in the latent space from which a latent vector is sampled, and its loss combining a reconstruction term with a Kullback-Leibler regularisation term that keeps the learned distribution close to a standard normal.
~\\

\noindent
\textbf{Decision thresholds and class imbalance.}
The detour class represents only $10\%$ of the flows. The two supervised models handle this imbalance with balanced class weights, inversely proportional to class frequency. The baselines and the autoencoders instead learn their decision threshold on benign training flows only, at a fixed nominal false-alarm rate of about $5\%$  (\texttt{THRESHOLD}), $20\%$ (\texttt{INTERVAL\_DELAY}) and $10\%$ (autoencoders) respectively. These nominal rates are calibration choices, and the last column of Table~\ref{tab:models_summary} shows that the two threshold baselines land close to their targets while the autoencoders stay below theirs, which confirms that the calibration transfers well to unseen flows. The two supervised models, which do not calibrate a false-positive rate but minimise a weighted classification loss, produce the lowest values. The residual gap between nominal and measured rates comes from the training flows used for calibration not being perfectly exchangeable with the test flows, since the $70\%/30\%$ split is temporal.

\FloatBarrier
\section{Evaluation Results} \label{section:results}
This section reports the influence of the three varying parameters, namely the parasite rate, the path length and the detour length. Every point aggregates the $\nbdataset$~datasets of the corresponding scenario, in each of which $10\%$ of the flows are deviated towards the detour path. In the $F_1$-score figures, the two baseline models appear in the first column (green boxplots), the two supervised models in the second (red) and the two unsupervised models in the third (blue), each boxplot displaying the median, the interquartile range (IQR) and whiskers extending to $1.5$ times the IQR. In the delay figures, which come from a single representative dataset, direct flows appear as blue times signs (\textcolor{direct_blue}{$\pmb{\times}$}) and detour flows as orange plus signs (\textcolor{detour_orange}{$\pmb{+}$}).

Throughout this section the interpretation rests on the queue occupancy measured at router $D_0$, where the direct and the detour paths separate. Its two outgoing interfaces hold two distinct egress queues, each fed by its own parasite source, so they are not a shared bottleneck, but $D_0$ is the first point at which the two classes stop experiencing the same conditions, everything upstream of it being common to both. At low parasite rates its queues hold at most ten packets, around \SI{90}{Mbps} they grow into the hundreds, and from \SI{140}{Mbps} they reach their $3000$-packet capacity almost permanently. Even in the most congested scenarios, the two
loss checks described in Section~3 confirm
that no packet from the monitored traffic is
dropped, so the delay measurements are not
confounded by packet losses.

\FloatBarrier
\subsection{Impact of Cross-Traffic Rate} \label{sub:parinfluence}
\begin{landscape}
\begin{figure*}[p]
    \centering
    \includegraphics[width=\linewidth]{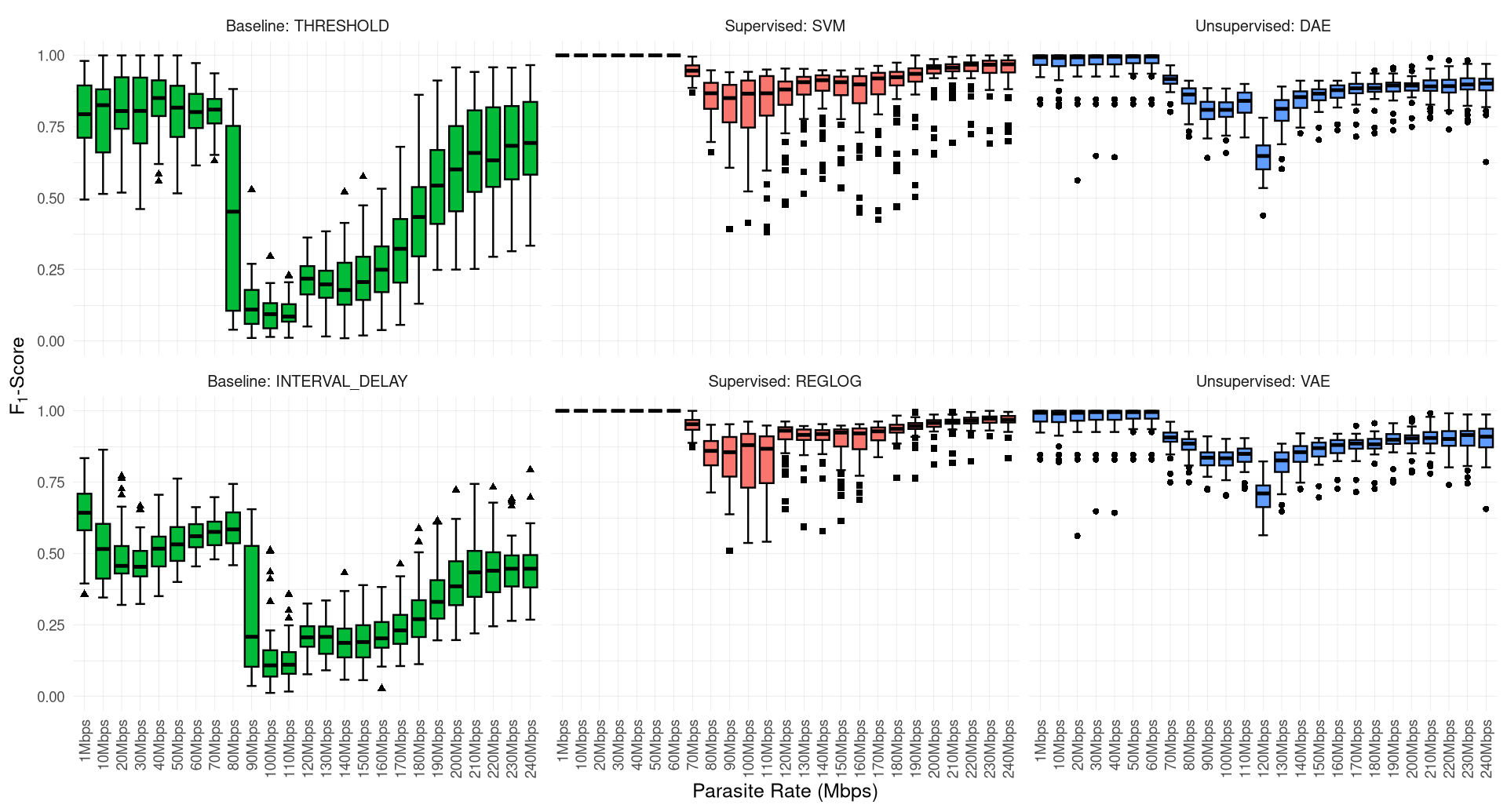}
    \caption{$F_1$-score of models as a function of the parasite rate in a basic network scenario. Path length: $4$ routers. Detour length: 1 on-detour router (5 routers on the detoured path).}
    \label{fig:parasiteloop}
\end{figure*}
\end{landscape}

Figure~\ref{fig:parasiteloop} shows the performance of the different models as a function of the parasite rate, from $1$ to $240$ Mbps, in the basic network of Figure~\ref{fig:basic_network}, where the direct path comprises four routers and the detour path adds one extra on-detour router.

Three distinct performance regimes are visible. In the low-load regime, between $1$ and $60$ Mbps, supervised and unsupervised models achieve $F_1$-scores around $1$ and baselines around $0.50$ to $0.80$. A degradation follows between $70$ and $120$ Mbps, deepest for the baselines and the autoencoders and less severe for the supervised models. A recovery regime runs from $130$ to $240$ Mbps, where supervised models return to $F_1$-scores around $1$, autoencoders reach $0.85$ and the baselines recover only partially, around $0.2$ to $0.6$. Between the two baselines, \textsf{THRESHOLD} is better than \textsf{INTERVAL\_DELAY} and serves as our reference, and the four learned models are globally better than \textsf{THRESHOLD}.
~\\

\begin{figure}
\centering
\begin{subfigure}{0.7\linewidth}
    \includegraphics[width=\textwidth]{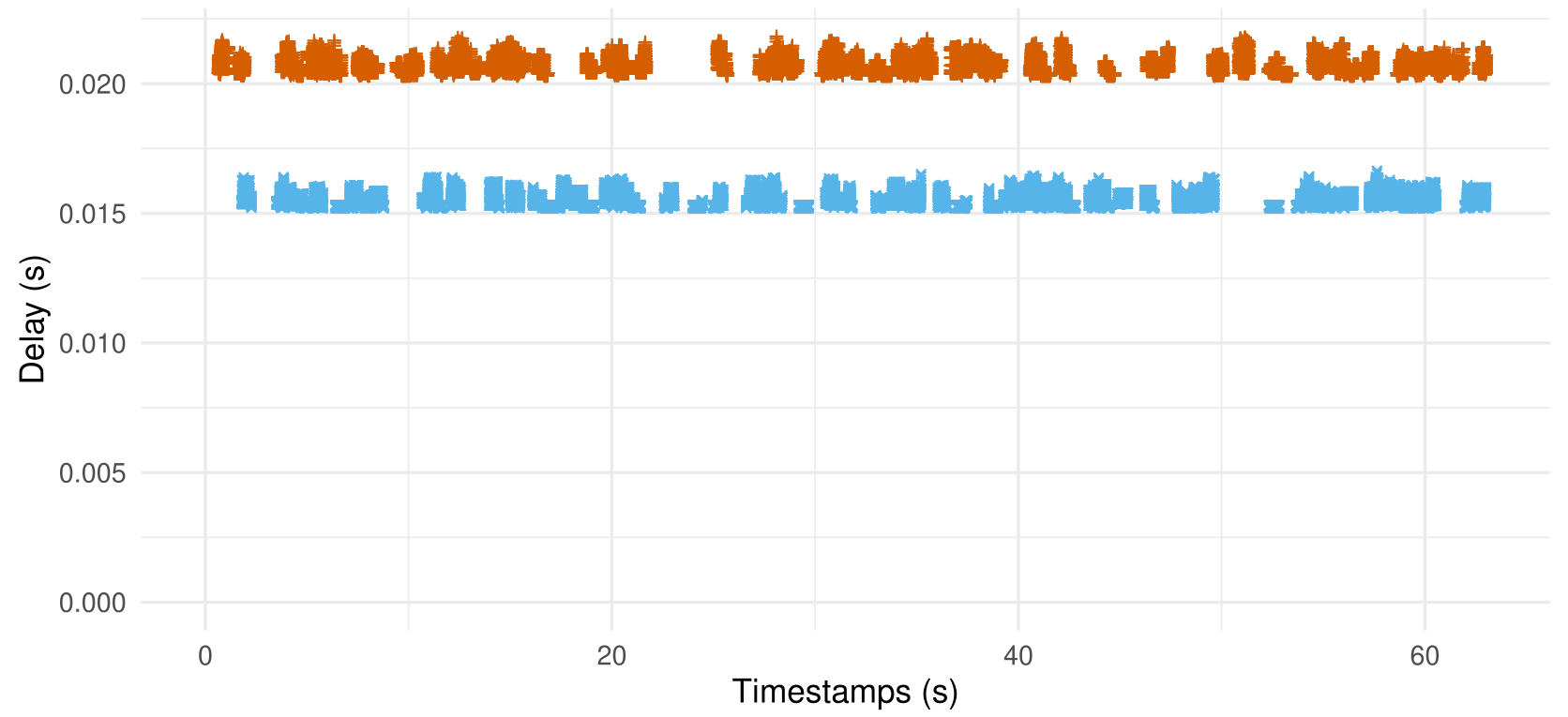}
  \caption{$60$ Mbps, low-load regime.}
  \label{fig:par0060}
\end{subfigure}
\hfill
\begin{subfigure}{0.7\linewidth}
    \includegraphics[width=\textwidth]{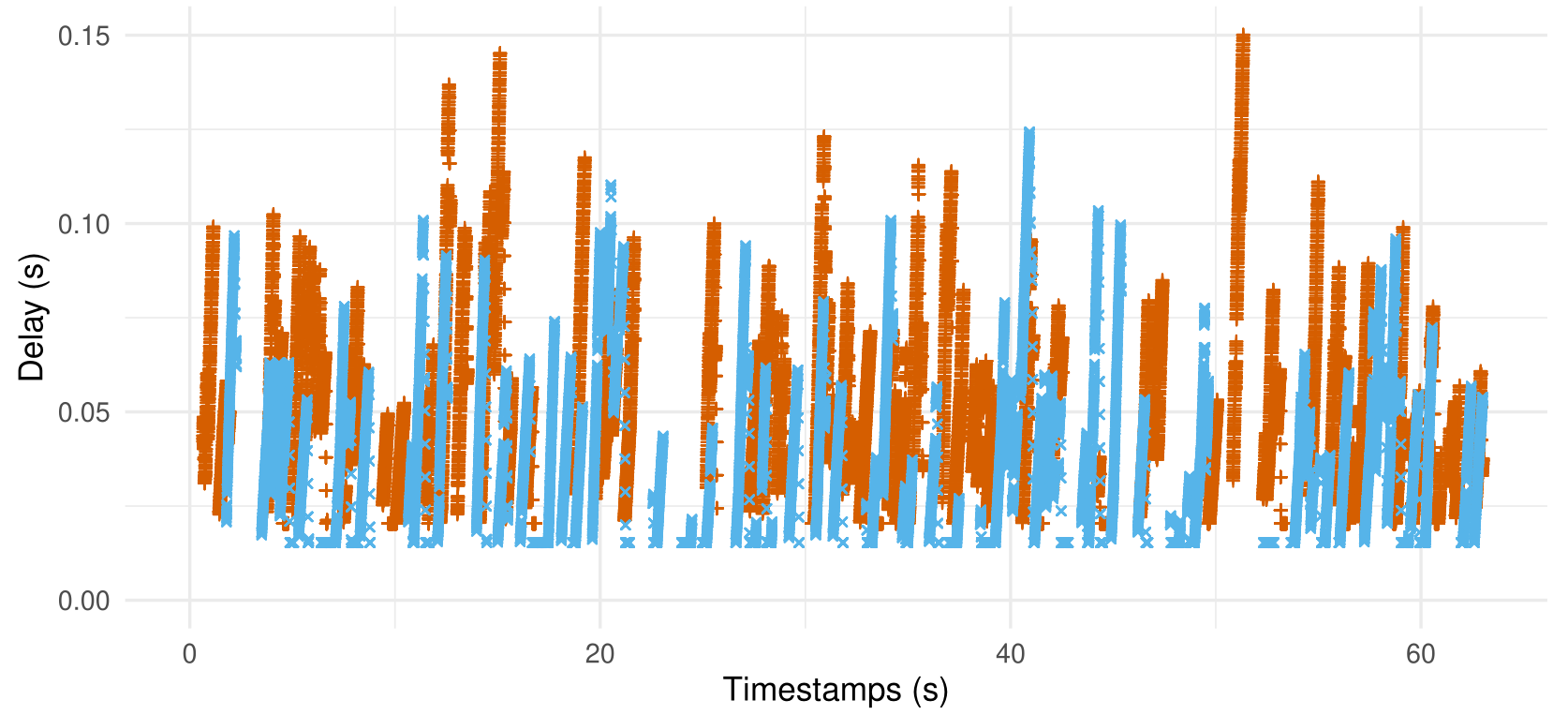}
  \caption{$120$ Mbps, degradation regime.}
  \label{fig:par00120}
\end{subfigure}
\hfill
\begin{subfigure}{0.7\linewidth}
   \includegraphics[width=\textwidth]{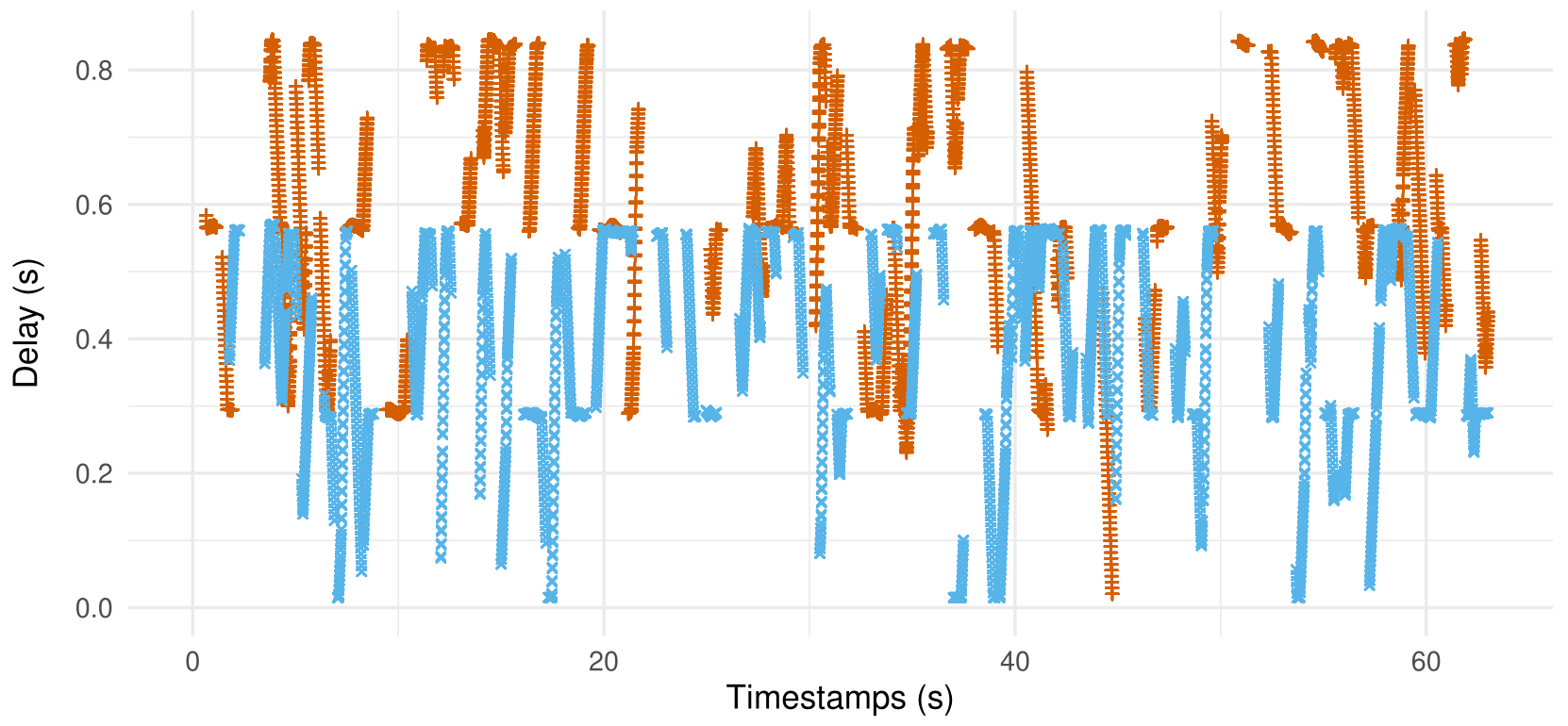}
 \caption{$200$ Mbps, recovery regime.}
 \label{fig:par00200}
\end{subfigure}
\caption{One-way delays as a function of the parasite rate, one representative run per regime. Detour length: 1 on-detour router. Path length: $4$~routers.}
\label{fig:delay_regimes}
\end{figure}

\noindent
\textbf{Analysis of Delay Distributions.} Figure~\ref{fig:delay_regimes} shows the delays in one representative run of each regime. Below \SI{60}{Mbps} the parasite traffic stays well under the \SI{120}{Mbps} capacity, the queues remain nearly empty, and the profile shows two stable narrow bands, direct flows clustering around \SI{15}{ms} and detour flows around \SI{20}{ms}, the \SI{5}{ms} gap being exactly the propagation delay of the additional link of the detour. Around \SI{120}{Mbps} the queues at $D_0$ alternate between empty and several hundred packets, so the variable queueing accumulated there overwhelms the fixed extra delay of the additional router and the two bands merge. Beyond \SI{140}{Mbps} the buffers saturate almost permanently, every packet waits the full drain time, and the two classes re-establish distinct bands at much higher absolute delays, because the detour accumulates the drain time of one more queue than the direct path.
~\\

\noindent
\textbf{Explaining detector performance across congestion regimes.} In the low-load regime, and despite the clear visual separation, the baselines achieve only moderate $F_1$-scores for a structural reason. The $Q95$ threshold is set from the training distribution of benign delays, which has a non-negligible upper tail, so short bursts push a few benign flows above it. The recall of \textsf{THRESHOLD} is $1$ but its mean precision is $0.7$, and \textsf{INTERVAL\_DELAY} faces the same issue from both sides of the interval, with a recall of $1$ and a mean precision of $0.4$. 
The supervised models separate the two bands easily, since a consistent \SI{5}{ms} offset across features places the decision boundary far from either cluster, so recall and precision are both $1$. 
The autoencoders, trained exclusively on benign flows, learn a compact representation of the narrow \SI{15}{ms} distribution, and any detour flow produces a reconstruction error above the $Q90$ benign threshold, giving a mean recall of $0.99$ and a precision around $0.95$.

In the degradation regime both baselines fail because they are anchored to a scalar delay statistic and have no mechanism to adapt to the variance structure of the delay process. 
The \textsf{THRESHOLD} rule is calibrated separately on benign training flows within each scenario. However, under moderate congestion, queueing variability increases the overlap between benign and detoured delay distributions, making a threshold based solely on mean delay less discriminative. As a result, benign flows frequently exceed the threshold, yielding an average precision of $0.3$ and $F_1$-scores near $0.2$. Similarly, the $[Q_{10},Q_{90}]$ interval used by \textsf{INTERVAL\_DELAY} cannot adequately separate the overlapping distributions, with its average precision dropping to $0.2$.
The \textsf{SVM} and \textsf{REGLOG} are more resilient because they exploit a multivariate feature space, in which linear or kernel-induced boundaries still partially separate the two classes when the raw delay series look nearly identical. Their dip from approximately $0.95$ to $0.85$ at $70$ to \SI{80}{Mbps} reflects the residual ambiguity. 
The autoencoders struggle more, because without label information the delays are too lookalike for the reconstruction error to exceed the $Q90$ threshold.

In the recovery regime the scalar delay statistics are separable again, but the two distributions are considerably wider than at low load, since the within-class variance driven by the fill-and-drain cycle of the routers is large and the tails overlap substantially. 
A threshold therefore captures the bulk of detour flows but generates false positives from the upper tail of the benign distribution and misses detour flows that temporarily experienced low delays during drain events, so \textsf{THRESHOLD} has average recall and precision of $0.5$ between $130$ and $240$ Mbps, and its $F_1$-scores improve with the parasite rate as the mean offset between the two classes grows. 
The supervised models instead discriminate on the properties of the delay series, since a direct sequence alternates between high-delay episodes, when the queue at $D_0$ is full, and low-delay moments, when it drains, whereas a detour flow experiences the same pattern plus an additional high-delay contribution from $D_1$, which makes its high-delay runs longer and its recoveries rarer, a difference that the run-length features quantify directly. 
The autoencoders improve for the same restored separability, but their reconstruction error gap is less sharp than at low load, since during the brief drain events both classes experience similarly low delays, which makes the feature vector of a detour flow temporarily resemble a benign one and produces false negatives.

\subsection{Impact of Direct-Path Length} \label{subsec:pathinfluence}
\begin{figure*}
    \centering
    \includegraphics[width=\linewidth]{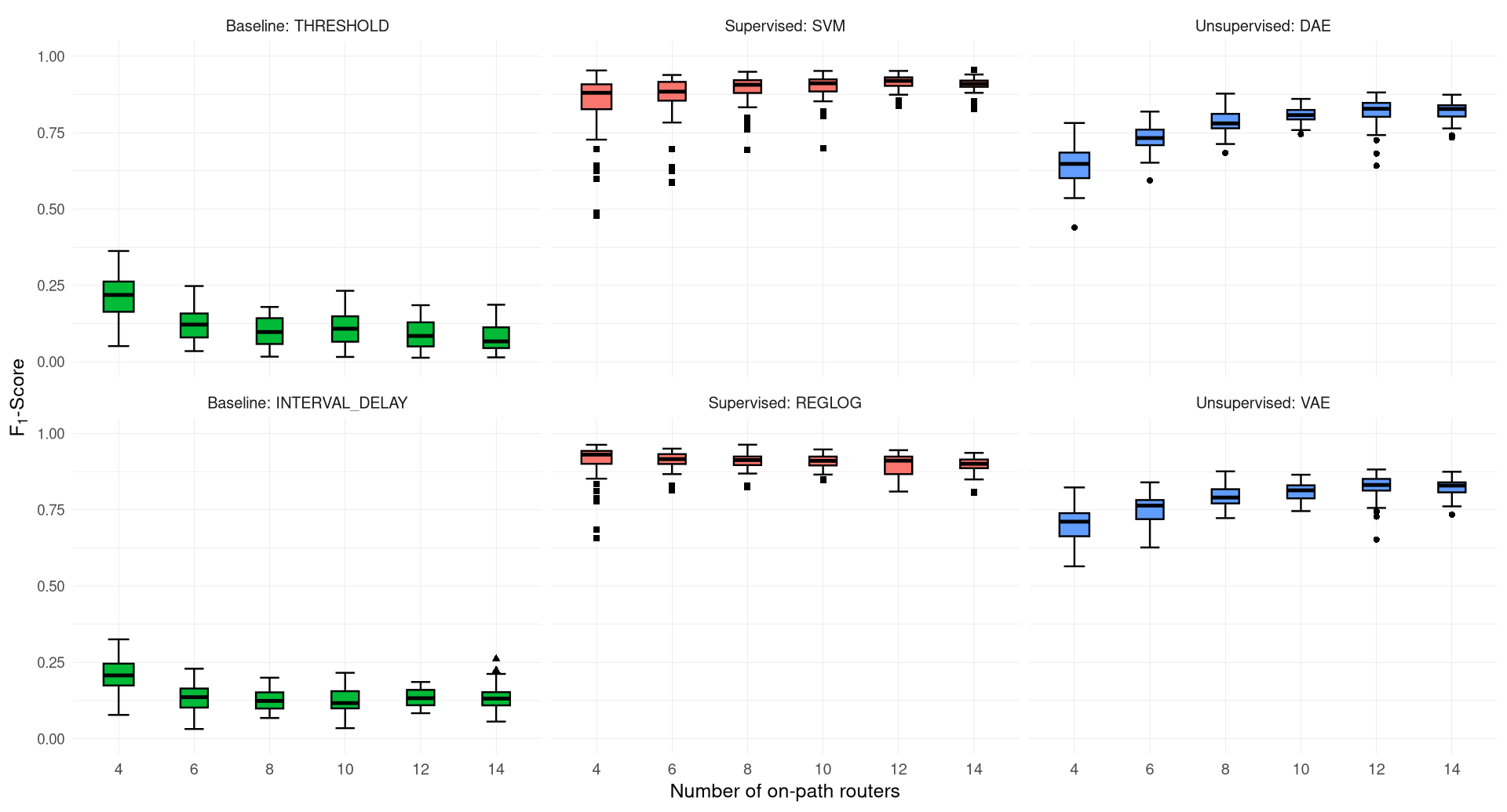}
    \caption{$F_1$-score of models as a function of the path length. Detour length: 1 on-detour router. Parasite rate: $120$~Mbps.}
    \label{fig:pathloop_120mbps}
\end{figure*}

Figure~\ref{fig:pathloop_120mbps} shows the performance as a function of the direct path length, with $1$ router on the detour portion and a parasite rate of \SI{120}{Mbps}. That rate is chosen because the models struggle most there, as seen in Section~\ref{sub:parinfluence}, so it exposes their limits when the path length varies.

The baseline models do not perform well, with $F_1$-scores below $0.25$, the supervised models reach around $0.85$ and the autoencoders sit in between, around $0.75$. The queues of $D_0$ have the same profile across all these scenarios, oscillating between $0$ and about $500$ packets with peaks near $750$, and the delays of the two classes overlap at every path length.

The models keep roughly the same performance across these path lengths, but this should not be read as a constant signal-to-noise ratio. Adding routers to the direct path injects extra queueing variability into both classes while the detour offset stays the same, so the detection SNR of Section~\ref{para:snr} decreases slightly as the path grows. The performance stays nearly flat for two reasons. First, a separate model is retrained for each path length. Second, the jitter-based features it relies on are relative measures, largely invariant to the absolute delay level.
At the default flow size of nine packets, the variability of short-window feature estimates may mask the modest reduction in detection SNR caused by additional queueing variability along longer paths. Complementary experiments with larger flow sizes ($27$ and $342$ packets), reproducible using the publicly available code and datasets, show that this performance degradation becomes more apparent for some learned detectors.

\subsection{Impact of Detour Length} \label{subsec:detourinfluence}
\begin{figure*}
    \centering
    \includegraphics[width=\textwidth]{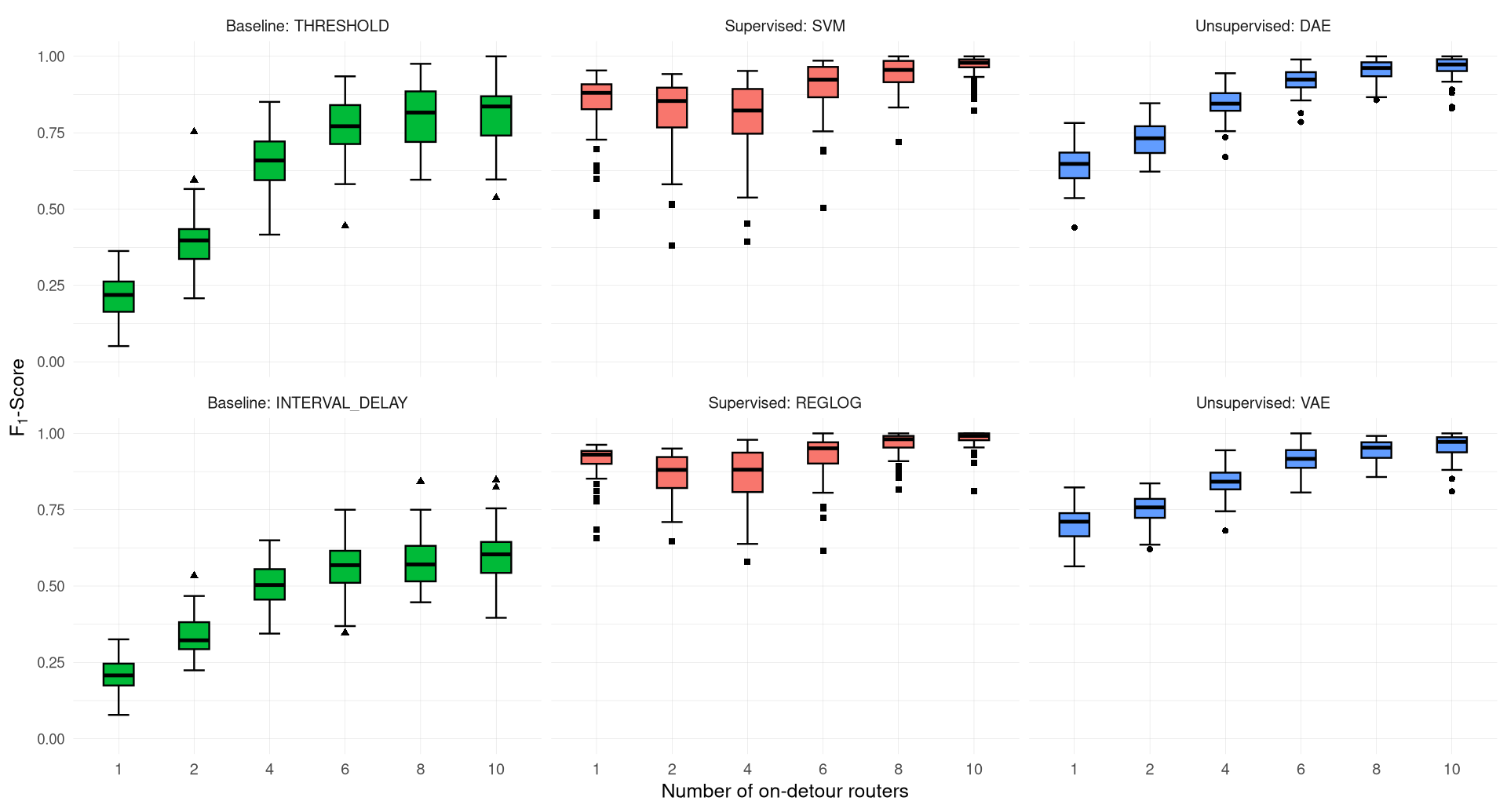}
    \caption{$F_1$-score of models as a function of the detour length. Path length: $4$~routers. Parasite rate: $120$~Mbps.}
    \label{fig:detourloop}
\end{figure*}

Figure~\ref{fig:detourloop} shows the performance as a function of the detour length, that is the number of on-detour routers, with a direct path of $4$ routers and a parasite rate of \SI{120}{Mbps}. The basic path length is chosen because Section~\ref{subsec:pathinfluence} shows that it has little influence on performance at this flow size.

All models perform better with a longer detour path, the supervised models staying above $0.85$ on average for every detour length and both supervised models and autoencoders remaining better than the baselines. 
At \SI{120}{Mbps} the queues of the intermediate routers are congested, which induces noise common to both classes and is the fundamental obstacle to detection in the degradation regime. What changes as routers are added on the detour path is the signal, since each additional router contributes a fixed propagation delay and its own queue. 
The queue at $D_2$, the first router exclusive to the detour path, exhibits similar occupancy peaks of around $600$ packets across detour lengths ranging from one to ten additional routers. This observation is consistent with comparable per-router delay contributions under our simulation assumptions.

As an approximation specific to this simulation, the additional delay induced by the detour grows roughly as \(N\times\delta\), where \(N\) is the number of on-detour routers and \(\delta\) represents a typical per-router contribution from propagation and queueing.
This linear relation assumes that every on-detour router adds a comparable and roughly additive contribution, which holds here because all links share the same capacity and propagation delay, but it should not be read as a general property, all the more so as these per-router queues are not strictly independent, the same packets traversing them in sequence. The direct delay, by contrast, stays the same, with an average around $0.03$ second across all these scenarios. 
Following the interpretation of Section~\ref{para:snr}, the signal grows approximately linearly with $N$ under our homogeneous simulation assumptions, while the intra-class dispersion is not expected to increase at the same rate. The resulting increase in the detection signal-to-noise ratio helps explain the monotone improvement in detection performance shown in Figure~\ref{fig:detourloop}.

\subsection{Detection across Multiple Detour Lengths} \label{subsec:genericmodel}
In the previous sections we trained dedicated models designed for specific, controlled scenarios. In realistic conditions, however, the detour length is unknown, which makes the choice of a model non-trivial. The direct path length, in contrast, is usually known, since path validation protocols operate over established routes, so the legitimate path length is a public parameter.

The parasite rate, which reflects the congestion level, could similarly be estimated beforehand, which would allow a model specific to those conditions. This is a working assumption, and it is worth stating what it would require. Estimating the load of a path is a classical measurement problem, usually formulated as available bandwidth estimation~\cite{prasad_bandwidth_2003}. Purely passive methods need access to every intermediate node, which the endpoint-only setting of this work excludes, so end-to-end methods rely on active probing. Probe rate methods such as Pathload~\cite{jain_pathload_2002} or pathChirp~\cite{ribeiro_pathchirp_2003} raise the probing rate until the one-way delays of the probe stream drift upwards, and probe gap methods such as Spruce~\cite{strauss_measurement_2003} infer the cross traffic from the dispersion of packet pairs. The probe rate family fits better here, since it uses the same one-way delay measurements that the detector already collects. Two limitations follow. Reported relative errors are large, commonly above $20\%$ and sometimes above $50\%$ depending on the tool and the load~\cite{ait_ali_end--end_2007}, and a single estimate takes on the order of ten seconds, so the congestion level could only be resolved into a few coarse classes and refreshed on a time scale far longer than a flow. A practical detector would therefore need either a small set of models covering wide load ranges or a model trained across load levels, and designing such an estimator is left for future work.

Since the detour length cannot be determined in advance, generic models capable of detecting detours of arbitrary lengths are required for robust detection in practical environments.
The generic models, covering $1$, $2$, $4$, $6$, $8$ and $10$ routers on the detour portion, are trained on the scenarios of Section~\ref{sub:parinfluence} for the parasite rate variation and of Section~\ref{subsec:pathinfluence} for the path length variation, and tested on a set containing the same six detour lengths, so that they see the full range of detour flows at once.

\subsubsection{Parasite rate influence on the generic models.} 
\begin{landscape}
\begin{figure}[p]
    \centering
    \includegraphics[width=\linewidth]{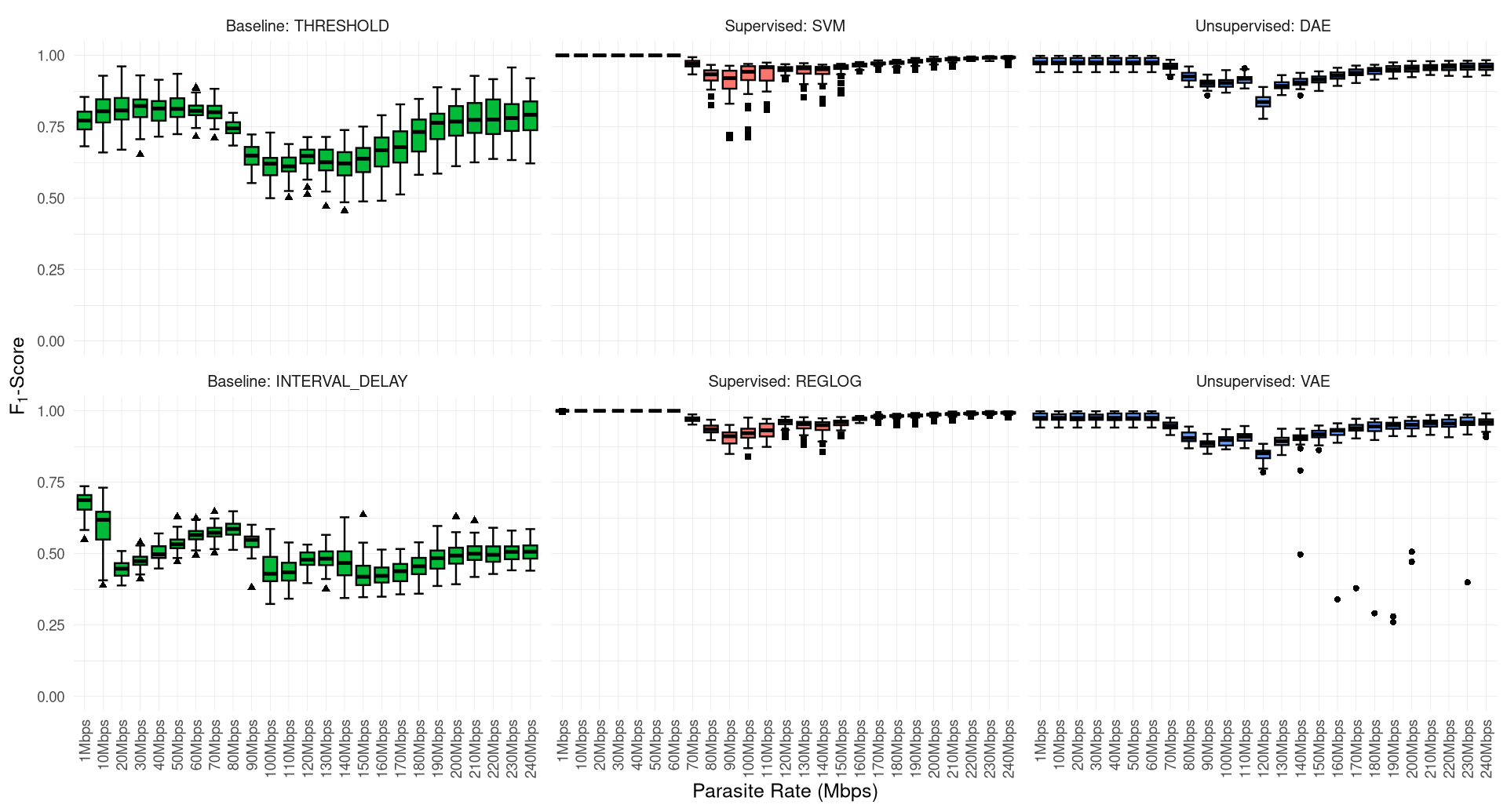}
    \caption{$F_1$-score of models as a function of the parasite rate. Detour lengths: 1, 2, 4, 6, 8, and 10 on-detour routers. Path length: $4$~routers.}
    \label{fig:parasiteloop_013579detour}
\end{figure}
\end{landscape}

The scenarios of Figure~\ref{fig:parasiteloop_013579detour} have a path length of $4$ routers, a detour length among $1$, $2$, $4$, $6$, $8$ or $10$ routers, and a varying parasite rate.

The variations are still present but less pronounced than for the specific models. For the baselines, this improvement comes from the mixed test set, in which long detours of more than four on-detour routers remain relatively detectable even in the degradation regime. 
The supervised models have near-perfect scores across all rates, \textsf{REGLOG} achieving $F_1$-scores around $0.92$ to $0.97$ at all parasite rates, including during the degradation regime, and the \textsf{SVM} around $0.95$ to $1.0$ outside that regime and $0.80$ to $0.90$ within it. 
%
The residual drop during the degradation regime for both supervised models reflects the difficulty of detecting short detours at high parasite rates, consistent with all previous results. The \textsf{DAE} and \textsf{VAE} maintain $F_1$-scores around $0.85$ to $0.95$ across most parasite rates.

\subsubsection{Path length influence on the generic models.} 
\begin{figure*}[!htbp]
    \centering
    \includegraphics[width=\textwidth]{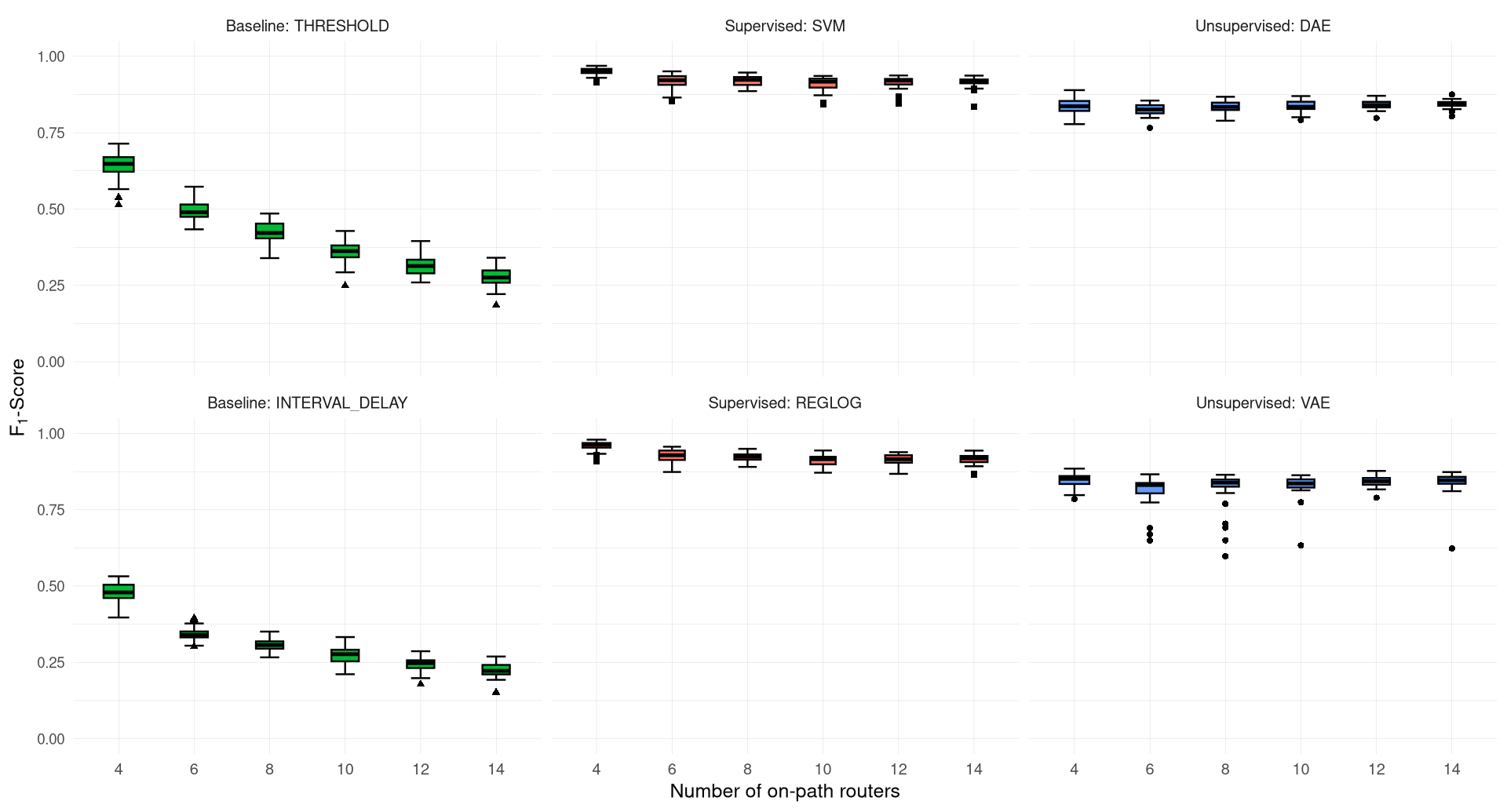}
    \caption{$F_1$-score of models as a function of the path length. Detour lengths: 1, 2, 4, 6, 8, and 10 on-detour routers. Parasite rate: $120$ Mbps.}
    \label{fig:pathloop_013579detour}
\end{figure*}

The scenarios of Figure~\ref{fig:pathloop_013579detour} have a parasite rate of \SI{120}{Mbps}, a detour length among the same six values, and a varying path length.

Baseline models degrade monotonically, \textsf{THRESHOLD} dropping from $0.65$ at $4$ routers to $0.30$ at $14$ routers and \textsf{INTERVAL\_DELAY} from $0.50$ to $0.25$, which is caused by the decreasing signal-to-noise ratio. The extra delay accumulated at the $N$ on-detour routers is constant regardless of how many routers are on the direct path, whereas the base delay of benign flows grows with the path length, so the detour offset becomes a progressively smaller fraction of the total delay variation, and the $Q95$ threshold, calibrated on benign flows from all path lengths, is increasingly approached by detour flows with small $N$, which sharply reduces recall. 
\textsf{SVM} and \textsf{REGLOG} are robust across all path lengths, with flat curves around $0.9$, because the high-dimensional feature space encodes the detour signal through relative features that are largely invariant to the absolute level of delay. Adding on-path routers increases the mean delay of both classes equally and leaves the jitter-based features, and hence the decision boundary, unchanged. 
The autoencoders also show stability, both settling around $0.83$ across path lengths.

\subsubsection{Detour length influence on the generic models.} 
\begin{figure*}[!htbp]
    \centering
    \includegraphics[width=\textwidth]{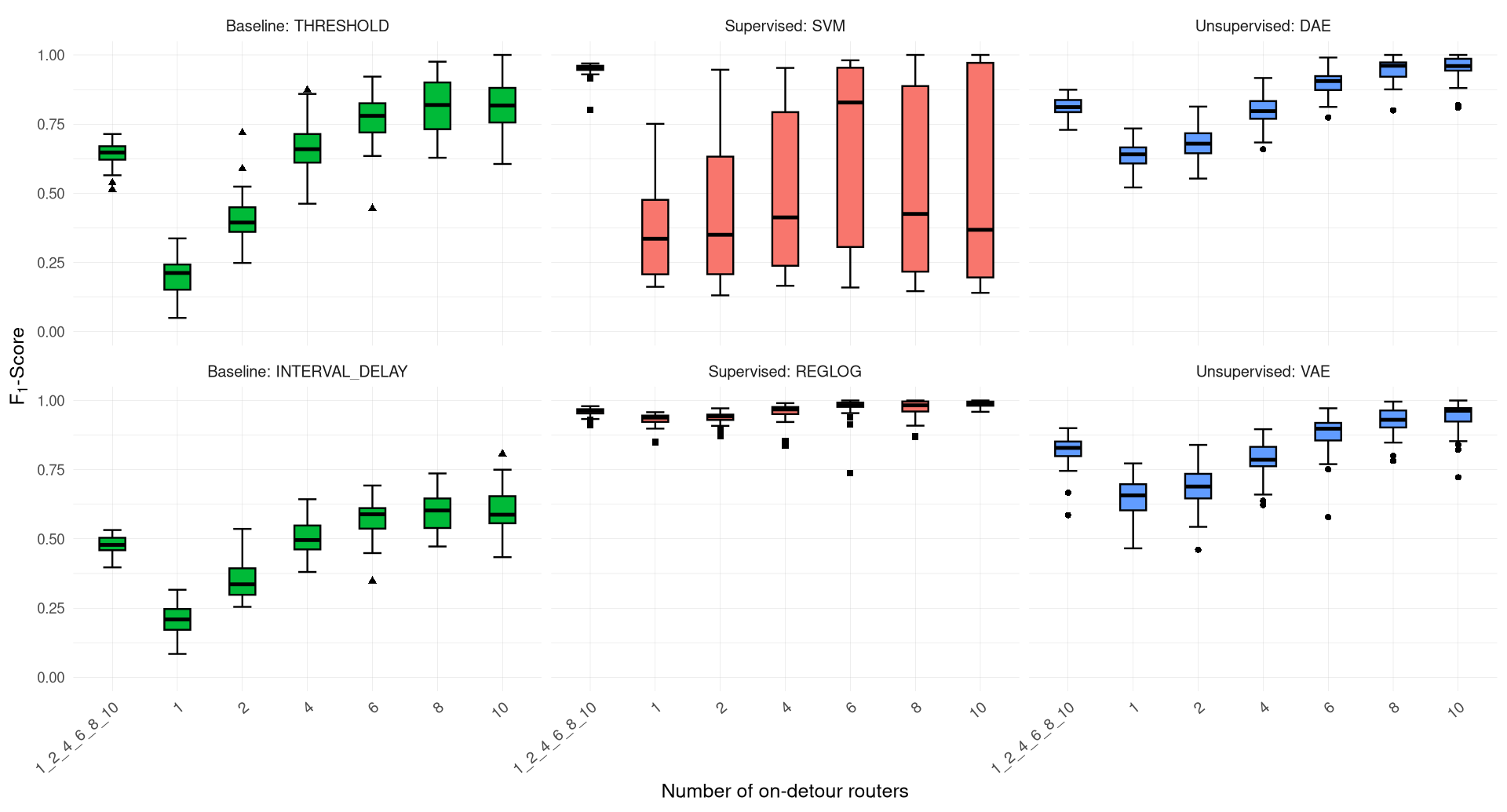}
    \caption{$F_1$-score of models as a function of the detour length. Detour length: $1$, $2$, $4$, $6$, $8$ or $10$~on-detour routers. Path length: $4$~routers. Parasite rate: $120$~Mbps.}
    \label{fig:detourloop_evolution013579detour}
\end{figure*}

The models of Figure~\ref{fig:detourloop_evolution013579detour} are trained on datasets containing the six detour lengths and evaluated on datasets comprising a single detour length, plus one additional scenario, on the first graduation, in which the training detour lengths are all present in the testing set.

On the mixed test set, \textsf{THRESHOLD} achieves $F_1$-scores around $0.61$ and \textsf{INTERVAL\_DELAY} around $0.47$, because that set contains many easy-to-detect large-$N$ flows, and the per-$N$ bars reproduce the monotone improvement already documented in Section~\ref{subsec:detourinfluence}. Mixed training provides no additional benefit to them, since their threshold depends only on the benign distribution, which does not change.

\textsf{REGLOG} is the only model that achieves a high and stable $F_1$-score across every individual detour length. Its positive linear coefficients correctly classify detour flows at all values of $N$, small-$N$ flows exceeding the decision boundary less strongly but consistently and large-$N$ flows exceeding it even more, and mixed training reinforces and diversifies the coefficient estimates without degrading any individual direction of generalization. On the mixed test set the \textsf{SVM} achieves $F_1$-scores around $0.95$, but on any single detour length they collapse to the order of $0.49$, with medians that vary with the detour length and very wide interquartile ranges, so $0.49$ should be read as an order of magnitude rather than as a stable score. Training on six distinct detour lengths creates a complex, multi-modal decision surface in the Gaussian feature space, in which the model learns separate detour islands for each training $N$ that overlap unpredictably at test time. On the mixed test set these islands collectively cover enough of the detour feature space, whereas on a single-$N$ test set the proportion of test flows falling within the relevant island varies strongly across splits, which produces high variance and a low median. The Gaussian kernel is therefore incompatible with generic deployment, whether trained on one or many detour lengths. 
The \textsf{DAE} and \textsf{VAE} improve monotonically with $N$, from $F_1$-scores around $0.64$ at $N=1$ to $0.95$ at $N=10$, the mixed training set providing a larger and more varied sample of benign flows, drawn from the different stochastic realisations of the runs, which slightly improves the $Q90$ calibration.

These three experiments confirm a clear and consistent ranking. \textsf{REGLOG} retains $F_1$-scores greater than $0.90$ under all three sources of variation, its linear and sparse representation providing a natural invariance to the absolute delay scale and extrapolating reliably in all directions from the training distribution. The \textsf{SVM} with mixed training is effective when the test distribution matches the training mixture but fails when individual detour lengths are isolated. Autoencoders perform substantially better with mixed training than with single-detour training, benefiting from richer benign-data calibration, but remain limited. Baselines offer the lowest absolute performance overall. 

\subsection{Detection under Variable-Rate Cross Traffic}
\label{sec:variable_rate_results}
All the experiments above rely on constant-rate parasite sources. This section evaluates the robustness of the detection models when the parasite traffic follows the variable-rate pipeline of Section~\ref{sec:variable_rate_model}, the topology, the routing, the feature set and the model configurations being unchanged.

\subsubsection{Motivation} Constant-rate parasite traffic produces regular congestion patterns that may inadvertently simplify the detection task, since the delay distributions of both classes remain relatively stable over time. In operational networks, background traffic is non-stationary, with temporal correlations and rate fluctuation, and a model that performs well under constant load but degrades under variable load would be of limited operational value. The variable-rate scenario addresses this concern by replacing every parasite source with a UDP source which rate fluctuates continuously between $1$ and \SI{160}{Mbps} at each update step. It introduces non-stationarity, temporal correlation and congestion episodes, three properties absent from the constant-rate scenario and present in operational traffic, so on these dimensions it is a more realistic setting. It has not been calibrated against real traffic traces, so we do not claim that its statistical properties reproduce those of any particular operational network, and it is used here as a controlled stress test rather than as a faithful traffic model.

Because every source uses independent random number generator streams, their rate trajectories decorrelate, and congestion episodes appear and dissipate over time scales comparable to the duration of a flow. During the low-rate troughs, which reach \SI{60}{Mbps}, the parasite load is well below the link capacity, which places the network in a regime equivalent to the easy-detection scenario of Section~\ref{sub:parinfluence}, whereas during the high-rate peaks, at \SI{130}{Mbps}, the load is in the degradation regime, where detection is hardest. A single simulation thus sweeps through regimes of varying difficulty within the same measurement window.

A consequence of source independence is that different links saturate at different times within the same simulation. Both classes share the path up to $D_0$ and no longer share any queue after that bifurcation point, since the two egress interfaces of $D_0$ are driven by their own parasite source, and the $D_1 \to A_1$ interface likewise maintains separate queues for direct and detour flows. 
The direct path therefore has two independently saturating queues against three for the detour path, and the total one-way delay of each class is the sum of the queueing delays on its own links, which fluctuate independently of the other class.
The delay difference between the two classes results from three contributions, namely the delay common to both paths up to $D_0$, the extra hop of the detour, and the congestion conditions specific to each branch. This last term is what distinguishes the variable-rate setting from the constant-rate one, since each branch can widen the gap between the classes, reduce it, or temporarily reverse it. This is a deliberate robustness scenario, representative of two routes carrying different background traffic, and its counterpart is that it does not isolate the effect of the additional router, which the constant-rate experiments of Section~\ref{subsec:detourinfluence} address instead.

\subsubsection{Impact on Delay Distributions}
\label{subsubsec:delayvarpara}
\begin{figure} 
    \centering
    \includegraphics[width=\columnwidth]{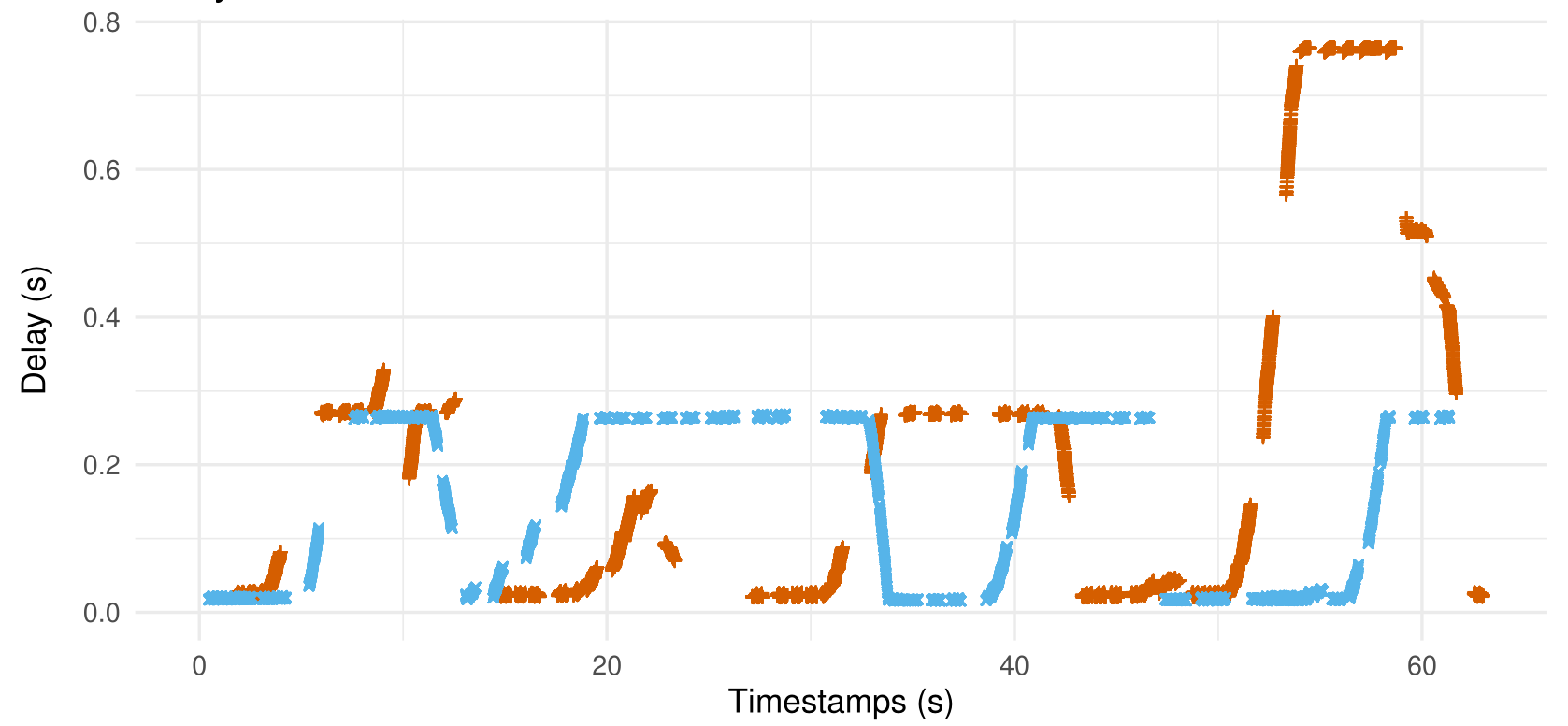}
    \caption{End-to-end delay distributions under variable-rate parasite traffic. Path length: $4$ routers. Detour length: 1 on-detour router (5 routers on the detoured path). The orange plus signs (\textcolor{detour_orange}{$\pmb{+}$}) are the detour delays and the blue times signs (\textcolor{direct_blue}{$\pmb{\times}$}) are the direct delays.}
    \label{fig:delay_distrib_variable}
\end{figure}

Under variable-rate parasite traffic, the delay distributions exhibit higher variance than in the constant-rate case. Figure~\ref{fig:delay_distrib_variable} illustrates this for a representative scenario and reveals three distinct regimes within the same simulation.

\begin{enumerate}
  \item \textbf{Low-load regime} (both classes at low delay, \textit{e.g.}\ $t \in [18{-}20]$\,s and $t \in [48{-}50]$\,s). All queues on both paths are near-empty, so the inter-class difference reduces to the fixed propagation offset from the extra router on the detour path.

  \item \textbf{Selective saturation regime} (one class elevated, the other low, \textit{e.g.}\ $t \in [20{-}30]$\,s or $t \in [33{-}40]$\,s). One or more queues on a single path saturate while the other path remains lightly loaded, so the class with the saturated queue experiences large delays while the other remains at propagation level. This regime produces the clearest inter-class separation in absolute delay, the gap being maximal when the detour-path queues saturate while the direct-path queues remain clear. Conversely, when the direct-path queues saturate alone, the inter-class gap can shrink or even reverse temporarily.

  \item \textbf{High-load regime} (both classes at elevated delay, detour substantially higher, \textit{e.g.}\ $t \in [55{-}62]$\,s). At peak overall load, several queues on both paths saturate simultaneously and the detour path accumulates delays from three saturating queues against one for the direct path, reaching \SI{0.8}{s} for detour flows versus \SI{0.25}{s} for direct flows. This is when the detour signal is largest.
\end{enumerate}

\begin{figure*} 
    \centering
    \includegraphics[width=\linewidth]{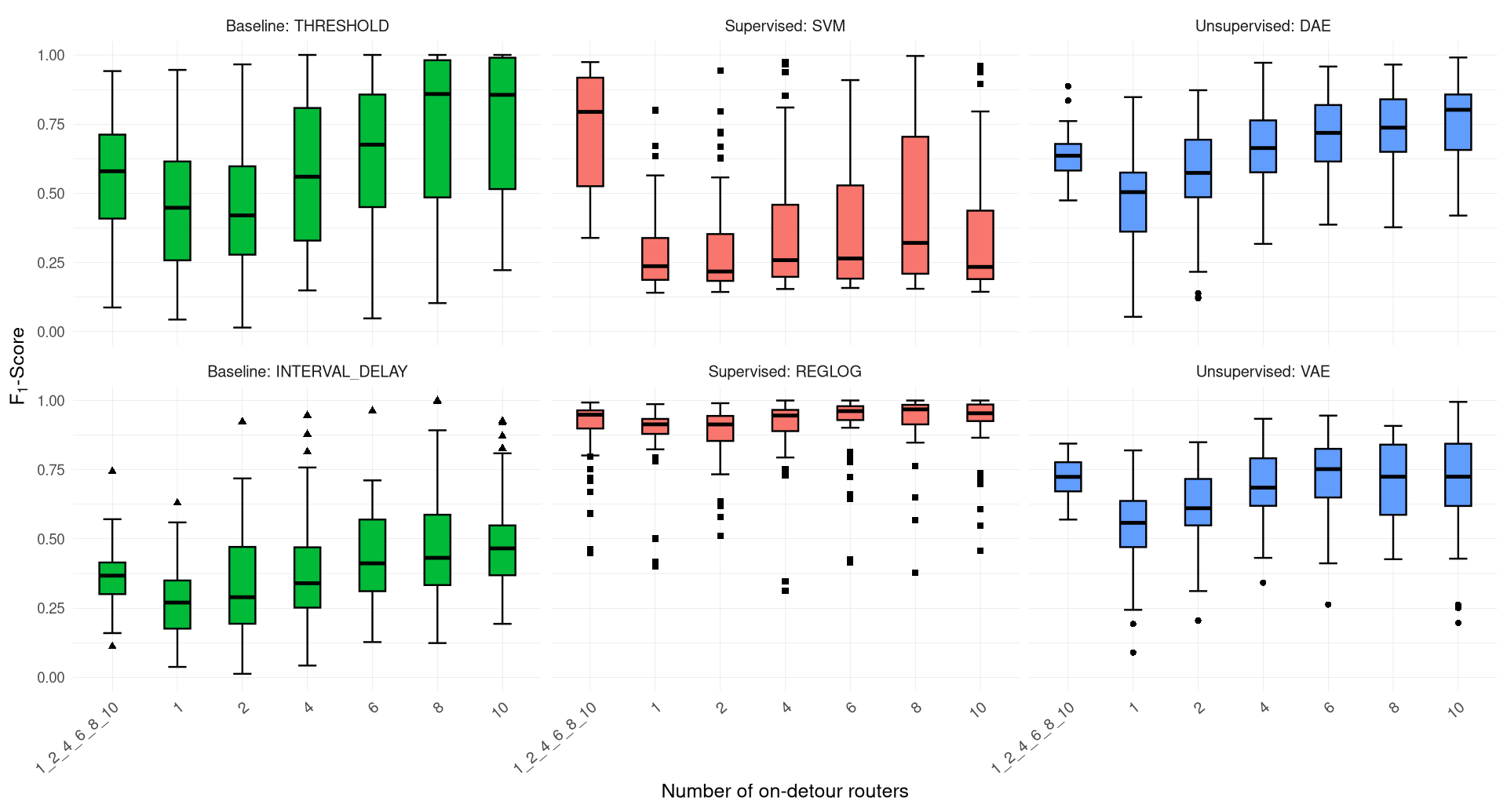}
    \caption{$F_1$-score of detection models under variable-rate parasite traffic as a function of detour length. Detour lengths: $1$, $2$, $4$, $6$, $8$, $10$ on-detour routers. Path length: $4$~routers. Flow size: $9$~packets.}
    \label{fig:f1_variable_detour}
\end{figure*}

The key difference from any constant-rate scenario is Regime~2, since the temporary class reversal it allows has no constant-rate equivalent. From a classification perspective, it introduces flows that are correctly labelled as direct but which delay exceeds that of co-occurring detour flows, which degrades any delay-threshold-based detector and increases feature overlap for all models. This explains the wider IQR observed in Figure~\ref{fig:f1_variable_detour}, since the regime distribution within a simulation window depends on the seed and some replications include more class-reversal episodes than others.

\subsubsection{Detection Performance Under Variable-Rate Traffic}

Two points of protocol must be stated first. The models evaluated here are trained and tested on variable-rate traffic, so the experiment measures the performance attainable within this regime, not the generalisation of a constant-rate model to a variable-rate one, which is a genuine distribution shift left for future work. As in the rest of the paper, the $70\%/30\%$ temporal split is applied inside each run and the scores are averaged over runs. The comparison also needs an explicit reference. The variable-rate sources sweep $[\SI{1}{Mbps}, \SI{160}{Mbps}]$ with a time-averaged rate close to \SI{80}{Mbps}, whereas the constant-rate scenario used for comparison is the \SI{120}{Mbps} one, the hardest of the sweep. The two settings therefore do not have the same mean offered load, and the comparison mixes the effect of non-stationarity with that of the mean load level. Separating them would require a constant-rate scenario of equal mean load, which is left for future work.

With this reference in mind, most models lose performance relative to the constant \SI{120}{Mbps} scenario, which confirms that non-stationary parasite traffic makes the detection task harder. The statement is not uniform, however, since \textsf{THRESHOLD} improves for the reason detailed below, the variable-rate traffic also spending part of its time in load regimes that are easier than a constant \SI{120}{Mbps} load. There are moreover wide interquartile ranges across all models at every individual detour length, because the three regimes contribute flows of radically different difficulty to the same simulation window and different seeds shift the phase of the saturation episodes. A replication in which training coincides with a low-rate episode and testing with a high-rate episode, or the reverse, yields a different performance from one in which both splits are balanced. Two distinct effects contribute to this dispersion and they do not have the same remedy. The test sets themselves contain different proportions of easy and difficult regimes, a difference in intrinsic difficulty that remains whatever the training set. The regimes present in the test split may also be under-represented in the training split of the same run, a component that can be reduced by training across several seeds or by balancing the regimes in the training set, adaptive regime detection being one possible answer among others.

\textsf{THRESHOLD} achieves $F_1$-scores around $0.47$ to $0.85$ across individual detour lengths, notably higher than its performance at constant \SI{120}{Mbps}, where they are around $0.22$ at $N=1$ and $0.80$ at $N=10$. This is a direct consequence of the three-regime structure, since the $Q95$ threshold is calibrated on a benign training distribution that includes flows from all three regimes. Regime~1 flows, at low load and small absolute delays, fall well below the threshold, and Regime~3 flows, at high load and very high detour delays, well above it, so both contribute to an average $F_1$-score higher than the constant-\SI{120}{Mbps} worst case. The wide IQR reflects the strong dependence on the regime distribution encountered in each replication.

\textsf{REGLOG} maintains high and stable performance across all detour lengths, with $F_1$-scores around $0.88$ to $0.95$ at all individual $N$ and a narrow IQR. Its sparse linear boundary on delay features captures the detour signal in all three regimes, through the per-router propagation offset in Regime~1, the independent jitter contribution of the extra router persisting above the shared noise in Regime~2, and the very large inter-class gap in Regime~3. The feature-level aggregation over a nine-packet flow naturally averages over the within-flow transitions between regimes, which the linear model handles by placing its boundary at the long-run average class separation. The \textsf{SVM} achieves $F_1$-scores around $0.80$ on the mixed test set but collapses to $0.22$ to $0.35$ on every individual detour length, reproducing the constant-rate pattern, so variable-rate traffic does not change the structural limitation of the RBF kernel for this generic model, and its wider IQR reflects the additional volatility of the non-stationary training conditions. The \textsf{DAE} and \textsf{VAE} improve monotonically with $N$, from $F_1$-scores around $0.74$ at $N=1$ to $0.93$ at $N=10$ for both, since flagging flows which reconstruction error exceeds the $Q90$ benign threshold remains valid across all three regimes, the detour feature vectors deviating from the benign training distribution in the same direction in each of them, by a magnitude that grows with $N$.

\subsubsection{Discussion}
The ranking of models is preserved under variable-rate traffic, namely \textsf{REGLOG} $>$ \textsf{VAE} $\approx$ \textsf{DAE} $>$ \textsf{THRESHOLD} $>$ \textsf{INTERVAL\_DELAY} $>$ \textsf{SVM} for individual detour lengths. The robustness of \textsf{REGLOG} comes from its linear boundary on features that capture the relative jitter difference between the two classes in all three regimes, including during selective saturation episodes where the detour path accumulates independent jitter from more queues than the direct path. Even a temporary class reversal in mean delay does not eliminate the structural difference in jitter variance between a path with two saturating queues and a path with three.

The variable-rate regime is not uniformly harder than the constant-rate ones. At low overall load it is easier than a constant \SI{120}{Mbps} scenario, and at peak load, under multi-link saturation, the detour signal is maximal. The constant \SI{120}{Mbps} scenario remains the most difficult constant-rate case for detection, whereas the variable-rate regime alternates between easier and harder episodes, which produces a moderate average difficulty with a high variance across replications. 

\subsection{Generalisation across Independent Simulation Runs}
\label{subsec:crossseed}
All the results presented so far use the temporal $70\%/30\%$ split within each run, which measures the ability to predict the most recent flows of a partially observed execution. A stricter question is whether a model generalises to a run never seen during training. To answer it, we apply a leave-one-run-out protocol, in which each of five runs of a scenario serves in turn as the test set while the model is trained on the flows of the four remaining runs, so that training and test flows never come from the same execution. The experiment covers two scenarios, one with constant-rate parasite traffic at \SI{120}{Mbps} and one with variable-rate parasite traffic, both using the generic models trained over the detour lengths $\{1,2,4,6,8,10\}$ with four routers on the direct path and nine-packet flows.

\begin{table}
\centering
\caption{\label{tab:crossseed}Detection performance under the within-run temporal split and under leave-one-run-out cross-seed evaluation. Median $F_1$-score over the runs, with the interquartile range in brackets.}
\begin{tabular}[t]{lp{5cm}p{4cm}}
\toprule
\textbf{Model} & \textbf{Within-run $70/30$} & \textbf{Cross-seed}\\
\midrule
\addlinespace[0.3em]
\multicolumn{3}{l}{\textbf{Constant rate}}\\
\hspace{1em}\textsf{THRESHOLD} & 0.65 [$0.62–0.67$] & 0.64 [$0.63–0.65$]\\
\hspace{1em}\textsf{INTERVAL\_DELAY} & 0.48 [$0.46–0.50$] & 0.45 [$0.45–0.46$]\\
\hspace{1em}\textsf{SVM} & 0.95 [$0.95–0.96$] & 0.84 [$0.71–0.84$]\\
\hspace{1em}\textsf{REGLOG} & 0.96 [$0.95–0.97$] & 0.97 [$0.96–0.97$]\\
\hspace{1em}\textsf{DAE} & 0.81 [$0.79–0.84$] & 0.82 [$0.81–0.83$]\\
\hspace{1em}\textsf{VAE} & 0.83 [$0.80–0.85$] & 0.83 [$0.83–0.86$]\\
\addlinespace[0.3em]
\multicolumn{3}{l}{\textbf{Variable rate}}\\
\hspace{1em}\textsf{THRESHOLD} & 0.58 [$0.41–0.71$] & 0.48 [$0.47–0.53$]\\
\hspace{1em}\textsf{INTERVAL\_DELAY} & 0.37 [$0.30–0.41$] & 0.35 [$0.35–0.35$]\\
\hspace{1em}\textsf{SVM} & 0.81 [$0.50–0.90$] & 0.86 [$0.75–0.89$]\\
\hspace{1em}\textsf{REGLOG} & 0.95 [$0.91–0.96$] & 0.97 [$0.97–0.97$]\\
\hspace{1em}\textsf{DAE} & 0.84 [$0.82–0.87$] &0.89 [$0.88–0.90$]\\
\hspace{1em}\textsf{VAE} & 0.84 [$0.80–0.88$] & 0.91 [$0.89–0.91$]\\
\bottomrule
\end{tabular}
\end{table}


Table~\ref{tab:crossseed} shows that several models maintain
comparable detection performance when trained and tested on
independent simulation runs, although the results vary across
models and traffic regimes. \textsf{REGLOG} maintains high
performance, reaching an $F_1$-score of $0.97$ in both regimes,
while the autoencoders achieve comparable or slightly improved
results. The \textsf{SVM} behaves differently, with its $F_1$-score decreasing from $0.95$ to $0.84$ under constant-rate traffic, but increasing slightly from $0.81$ to $0.86$ under variable-rate traffic. These results suggest that learned timing signatures can remain informative across independent traffic realisations, although this robustness is model-dependent.

The most informative change is the dispersion. Under variable-rate traffic, the interquartile range of the \textsf{SVM} collapses from $0.4$ to $0.14$, and the same contraction affects \textsf{REGLOG} and the \textsf{VAE}. This confirms the interpretation of Section~\ref{subsubsec:delayvarpara}, where the dispersion across replications was attributed to two distinct effects. The component caused by congestion regimes being under-represented in the training split of a single run is removed when the training set spans several runs, whereas the component caused by the intrinsic difficulty of each test set remains.

The two baselines behave in the opposite way and lose a little performance, \textsf{THRESHOLD} falling from $0.58$ to $0.48$ under variable-rate traffic. This follows from their decision rule, since calibrating a single threshold over pooled runs averages it over congestion conditions that differ from those of the test run, whereas the within-run split calibrates it on flows recorded just before the test period. Unlike the learned models, they do not benefit from a larger and more diverse training set.
~\\

\noindent
\textbf{Scope.} Two points bound this experiment. First, the two protocols differ in two respects at once, the relation between training and test flows, and the size of the training set, since leave-one-run-out trains on four complete runs whereas the within-run split trains on $70\%$ of a single one. The improvement observed for the learned models cannot therefore be attributed to generalisation alone, but the comparison does establish that training on entirely distinct runs does not degrade detection, which is the point at issue. Second, the verification uses five datasets on two scenarios rather than the full experimental grid, since it requires retraining every model once per run. Extending it is left to future work.

\FloatBarrier
\section{Conclusion and Future Work}
\label{sec:limitations-perspectives}

In this paper, we presented an evaluation methodology for benchmarking detour attack detection methods that rely on the end-to-end delay to distinguish detoured from direct traffic. We evaluated supervised and unsupervised machine learning models, together with two non-ML baselines, on datasets generated with the \textsf{ns-3} simulator over a wide range of scenarios varying the detour length, the path length and the network congestion, and we interpreted the results through the delay distributions and the queue occupancy measured inside the simulated network. In terms of $F_1$-score, ML-based models outperform the non-ML methods, and supervised models yield better overall results than unsupervised ones. The study of generic models shows that a model trained on a given detour length still detects longer detours, which are easier cases, but degrades on shorter ones, and \textsf{REGLOG} obtains the best $F_1$-scores in scenarios involving multiple detour lengths with varying path lengths or parasite rates. Extending the evaluation to variable-rate parasite traffic shows that most models degrade under non-stationary conditions, although the comparison depends on the constant-rate scenario taken as a reference, since the variable-rate traffic also spends part of its time in easier load regimes than a constant \SI{120}{Mbps} load. Table~\ref{tab:perf_summary} gathers all the results. These findings underline the importance of evaluating detection methods under realistic traffic conditions before considering operational deployment.

Several limitations of this study suggest directions for future work:

\begin{itemize}
    \item \textbf{Threat model.} The adversary is passive and diverts whole flows. An adaptive adversary could minimize the delay footprint of the detour by selecting low-latency detour paths, throttling traffic on detour links or introducing artificial delays on the direct path. It could also divert only a subset of the packets of a flow, or alternate between the two paths over time, which would dilute the timing signal within a measurement window and may require shorter windows or dedicated features. Evaluating robustness against these strategies is essential for security-critical deployments.

    \item \textbf{Simulation assumptions.} Clocks are perfectly synchronized, every link has a uniform propagation delay of \SI{5}{ms} and every packet has the same size. Residual clock drift in the sub-ms range could bias the measured one-way delays for small detour lengths. Heterogeneous propagation delays, which vary by orders of magnitude in operational networks, would alter the relative contribution of queueing to the total delay and therefore the discriminative power of delay-based features. The fixed packet size makes the packet-size regression features non-identifiable, so they should either be re-evaluated with variable packet sizes or removed from the candidate set.

\begin{landscape}
\begin{table*}[p]
\centering
\caption{\label{tab:perf_summary}Summary of detection performance (median $F_1$-score [$Q25$--$Q75$]) across all experimental axes. Flow size: $9$ packets. Models are grouped into baselines (top), supervised (middle), and unsupervised (bottom). (Legend: R = router; detour lengths count additional routers)}
\centering
\resizebox{\linewidth}{!}{%
\begin{tabular}[t]{>{\raggedright\arraybackslash}p{3.0cm}>{\raggedright\arraybackslash}p{2cm}>{\raggedright\arraybackslash}p{2cm}>{\raggedright\arraybackslash}p{2cm}>{\raggedright\arraybackslash}p{2cm}>{\raggedright\arraybackslash}p{2cm}>{\raggedright\arraybackslash}p{2cm}>{\raggedright\arraybackslash}p{2cm}>{\raggedright\arraybackslash}p{2.1cm}>{\raggedright\arraybackslash}p{2.3cm}}
\toprule
\multicolumn{1}{c}{ } & \multicolumn{3}{c}{\textbf{Parasite Rate}} & \multicolumn{2}{c}{\textbf{Path Length}} & \multicolumn{2}{c}{\textbf{Detour Length} } & \multicolumn{2}{c}{\textbf{Cross-scenario}} \\
\multicolumn{1}{c}{ } & \multicolumn{3}{c}{(path = 4R, detour = 1R)} & \multicolumn{2}{c}{(120 Mbps, detour = 1R)} & \multicolumn{2}{c}{(120 Mbps, path = 4R)} & \multicolumn{2}{c}{(detour = 1, 2, 4, 6, 8, 10R)} \\
\cmidrule(l{3pt}r{3pt}){2-4} \cmidrule(l{3pt}r{3pt}){5-6} \cmidrule(l{3pt}r{3pt}){7-8} \cmidrule(l{3pt}r{3pt}){9-10}
\textbf{Model} & Low
($\leq$60 Mbps) & Degradation
(70--120 Mbps) & Recovery
($\geq$130 Mbps) & Short (4 routers) & Long (14 routers) & Short (1 on-detour router) & Long (10 on-detour routers) & Generic (120 Mbps)
& Variable parasite rate \\
\midrule
\addlinespace[0.3em]
\multicolumn{10}{l}{\textbf{Baselines}}\\
\textsf{\hspace{0.1em}THRESHOLD} & 0.79 [0.70–0.89] & 0.16 [0.08–0.45] & 0.43 [0.25–0.67] & 0.22 [0.17–0.26] & 0.06 [0.04–0.12] & 0.22 [0.17–0.26] & 0.84 [0.76–0.87] & 0.65 [0.62–0.67] & 0.58 [0.41–0.71]\\
\textsf{\hspace{0.1em}INTERVAL\_DELAY} & 0.64 [0.57–0.69] & 0.23 [0.12–0.55] & 0.31 [0.21–0.43] & 0.20 [0.18–0.25] & 0.13 [0.11–0.15] & 0.20 [0.18–0.25] & 0.61 [0.55–0.65] & 0.48 [0.46–0.50] & 0.37 [0.30–0.41]\\
\midrule
\addlinespace[0.3em]
\multicolumn{10}{l}{\textbf{Supervised}}\\
\textsf{\hspace{0.1em}SVM} & 1.00 [1.00–1.00] & 0.89 [0.81–0.93] & 0.93 [0.90–0.96] & 0.87 [0.80–0.91] & 0.91 [0.90–0.92] & 0.88 [0.83–0.91] & 0.98 [0.96–0.99] & 0.95 [0.95–0.96] & 0.79 [0.53–0.92]\\
\textsf{\hspace{0.1em}REGLOG} & 1.00 [1.00–1.00] & 0.89 [0.81–0.94] & 0.94 [0.91–0.96] & 0.93 [0.87–0.94] & 0.90 [0.89–0.92] & 0.93 [0.87–0.94] & 0.99 [0.98–1.00] & 0.96 [0.95–0.97] & 0.95 [0.90–0.96]\\
\midrule
\addlinespace[0.3em]
\multicolumn{10}{l}{\textbf{Unsupervised}}\\
\textsf{\hspace{0.1em}DAE} & 0.99 [0.97–1.00] & 0.83 [0.76–0.88] & 0.88 [0.85–0.90] & 0.65 [0.60–0.68] & 0.83 [0.80–0.84] & 0.65 [0.60–0.68] & 0.97 [0.95–0.99] & 0.84 [0.82–0.84] & 0.86 [0.83–0.88]\\
\textsf{\hspace{0.1em}VAE} & 0.99 [0.96–1.00] & 0.85 [0.79–0.89] & 0.89 [0.86–0.91] & 0.71 [0.66–0.74] & 0.83 [0.81–0.84] & 0.71 [0.66–0.74] & 0.97 [0.94–0.99] & 0.84 [0.83–0.86] & 0.87 [0.84–0.89]\\
\bottomrule
\multicolumn{10}{l}{\rule{0pt}{0.1em}\textit{Note:}}\\
\multicolumn{10}{l}{\rule{0pt}{0.1em}Each cell shows median [Q25--Q75] of $F_1$-scores across replicates.}\\
\end{tabular}
}
\end{table*}
\end{landscape}

    \item \textbf{Evaluation protocol.} Most results train on the first $70\%$ and test on the last $30\%$ of the same run, which measures the ability to predict the near future of a partially observed execution. Section~\ref{subsec:crossseed} complements them with a leave-one-run-out evaluation on two scenarios, where detection is not degraded and the dispersion across replications is markedly reduced, but extending that protocol to the whole grid requires retraining every model once per run. Hyperparameters and alert thresholds were also selected on the training portion of each run, without a dedicated validation set. A held-out validation set or a cross-validation across seeds would give a more rigorous tuning methodology and would allow the achieved false-positive rates to be compared on an equal footing. Finally, at a fixed simulation duration a larger flow size mechanically reduces the number of flows, most visibly at $342$ packets, so subsampling the short flows would be needed to isolate the effect of the flow size itself.

    \item \textbf{Feature set.} Two candidate features encode the position of a flow within the simulation and could act as a temporal shortcut. The ablation reported in the supplementary material shows that removing them never degrades detection and improves it for three models out of four, so excluding them would be the safer choice. In the other direction, the same material measures how far the \nbfeature-feature set can be reduced by keeping one representative per correlation cluster and reports the price paid in $F_1$-score, a reduction that would lower the computational and storage cost of an operational deployment.

    \item \textbf{Online operation.} The models are trained offline on pre-collected datasets. An operational system would need to adapt to changing network conditions in real time, which suggests online learning or adaptive feature normalization strategies.
\end{itemize}

\backmatter




\bmhead{Acknowledgements}

The authors acknowledge the support of the Chaire de confiance numérique (12LIMO11LIMOS on FCA) of the Clermont Auvergne University Foundation.




\subsection*{Data availability}
The data is available on Zenedo at the address: \url{https://doi.org/10.5281/zenodo.22079121}.

\subsection*{Code availability}
The code is available on GitHub at the address: \url{https://github.com/dchagn0n/scratch}.

\bibliographystyle{sn-aps}
\bibliography{bibliographie}

\end{document}